%% file: main.tex
\documentclass[conference]{IEEEtran}
\IEEEoverridecommandlockouts

\usepackage{comment}
\usepackage{cite}
\usepackage{amsmath,amssymb,amsfonts}
\usepackage{algorithmic}
\usepackage{graphicx}
\usepackage{textcomp}
\usepackage{xcolor}
\usepackage{multirow}
\usepackage{graphicx}
\usepackage{longtable}
\usepackage{enumitem}
\usepackage{listings}
\usepackage{algorithm}
\usepackage{algorithmic}
\usepackage{subcaption}
\usepackage[utf8]{inputenc}
\usepackage[T1]{fontenc}
\usepackage{tikz}
\usepackage[hidelinks]{hyperref}
\usepackage[margin=0.7in]{geometry}
\usepackage{booktabs,array,seqsplit}
\usepackage[hidelinks]{hyperref}
\usepackage{xspace}
\usepackage{tabularx}
\lstdefinestyle{mystyle}{
  basicstyle=\ttfamily\small,
  numbers=left,
  numberstyle=\tiny,
  stepnumber=1,
  numbersep=8pt,
  keywordstyle=\color{blue},
  stringstyle=\color{teal},
  commentstyle=\color{gray},
  breaklines=true,
  frame=single,
  tabsize=2
}
\def\BibTeX{{\rm B\kern-.05em{\sc i\kern-.025em b}\kern-.08em
    T\kern-.1667em\lower.7ex\hbox{E}\kern-.125emX}}

\newcommand{\SHIBA}{\textsc{SHIBA}\xspace}

\begin{document}

\title{\LARGE \SHIBA: Benchmarking In-Database ML Inference \\over Images and Relational Data

}

\author{\IEEEauthorblockN{ Douglass Oscarson, Jaykumar Tandel, Lulu Xie, Jia Zou}
\IEEEauthorblockA{
\textit{Arizona State University, US}
}
\and
\IEEEauthorblockN{ Arun Iyengar}
\IEEEauthorblockA{
\textit{Intelligent Data Management and Analytics LLC, US}}
}

\maketitle

\begin{abstract}
Emerging applications such as identity-document fraud detection require SQL queries that invoke machine learning inference over image data and tabular metadata together, nesting predictions in \texttt{SELECT}, \texttt{WHERE}, \texttt{HAVING}, and \texttt{ORDER BY} clauses. Modern database systems support such workloads through Python user-defined functions (UDFs), but their UDF execution models differ substantially in how inference is batched, parallelized, cached, and moved between the query engine and the Python runtime. No existing benchmark evaluates these design choices on realistic multi-modal AI/ML inference queries.

We present \SHIBA, a benchmark for in-database inference over images and relational data. \SHIBA builds on the IDNet identity-document dataset~\cite{xie2024idnet} and a synthetic toll-audit table, scaled to 1k, 10k, and 100k unique documents, and defines ten query templates instantiated as 20 queries with models spanning an XGBoost classifier, a customized CNN, ResNet50, and ViT. We evaluate five systems (Spark, PostgreSQL, EvaDB, DuckDB, and ClickHouse) with both naive and optimized Python UDF implementations, on CPU and GPU.
Our results show that inference dominates end-to-end latency in nearly all queries, so performance is decided by the UDF execution mechanism rather than the relational engine: vectorized invocation matters most for lightweight models, model caching, parallelism, and GPU acceleration for heavy ones. We also identify concrete pitfalls, including duplicate UDF evaluation in Spark's \texttt{ORDER BY} plans and the inability to eliminate redundant UDFs across operators in all systems except ClickHouse, and show that no system dominates: Spark and PostgreSQL are the only systems to run every query at 1k and 10k scales on CPU/GPU, while EvaDB, DuckDB, and ClickHouse win on specific query shapes but lack generality or scalability. All datasets, models, queries, and scripts are publicly available.
\end{abstract}


\input{introduction}
\input{related-works}

\input{benchmark-design}
\input{experiment-setup}

\input{results}

\input{lessons}
\input{conclusions}

\bibliographystyle{IEEEtran}
\bibliography{jia, oscarson, sample}
\clearpage
\newpage
\input{appendix}

\end{document}

%% file: introduction.tex
\vspace{-6pt}
\section{Introduction}
\label{sec:intro}
A growing class of data-driven applications needs machine learning (ML) inference and relational processing in the same query. Detecting fraudulent identity documents (e.g., passports, driver's license), for example, requires a model to inspect the document image while other predicates examine the document's structured metadata, and the result may feed a join with an external audit table, a group-wise filter, or a ranking. Manufacturing anomaly detection, video surveillance, traffic management, and insurance claims processing follow the same pattern: images and tabular records describing the same entity, queried together. Timely fraud detection alone is a multi-billion-dollar concern across finance, healthcare, travel, and government~\cite{onfido}.

Running such inference inside the database, rather than exporting data to a separate ML serving system, avoids data movement and its latency~\cite{guan2023comparison,zhou2024serving}, reduces privacy exposure for regulated data~\cite{annas2003hipaa}, lowers operational overhead~\cite{amazon-tco,crankshaw2017clipper}, and opens the door to co-optimizing SQL and ML operators~\cite{park2022end,zhang2025mitigating,gaussml, zhou2026cactusdb, chowdhury2026inferf}. Consequently, nearly every modern data system now lets developers embed inference in SQL through Python user-defined functions (UDFs): Spark's Pandas UDFs~\cite{jin2017pandasudf, pyspark}, PostgreSQL's PL/Python~\cite{postgresqldb}, DuckDB's Arrow-typed Python functions~\cite{raasveldt2019duckdb}, ClickHouse's executable UDFs~\cite{schulze2024clickhouse}, and purpose-built systems such as EvaDB~\cite{evadb_optimization}. In this work, we focus on these five representative systems and exclude proprietary systems~\cite{snowflake_python_udf, sqlserver_native_scoring, bisong2019google} or systems that do not have sufficient support for Python UDFs~\cite{zhou2026cactusdb, jankov12declarative, DBLP:journals/pvldb/YuanJZTBJ21, zou2018plinycompute}.

\noindent\textbf{The design space is wide, and its performance consequences are unknown.} 
Although these systems expose a superficially similar interface, e.g., \texttt{predict\_udf(image)} in a SQL clause, they differ in almost every decision that determines inference cost (Tab.~\ref{tab:design-space}): whether the Python runtime lives inside the engine process or in separate workers; whether UDF execution is threaded independently of query execution or serialized behind a single interpreter; whether rows are sent to Python UDFs one at a time, in Arrow batches, or over a pipe; whether the model survives across calls, sessions, or processes; and whether the query optimizer can co-optimize UDFs and relational operators. It is important to inform system practitioners or designers about which of them matter, by how much, and for which kinds of models and queries.

\noindent\textbf{Existing benchmarks and evaluations do not answer this question.}
TPCx-AI~\cite{tpcxai} evaluates end-to-end data science pipelines, but its reference implementations hand features to external ML frameworks rather than running inference inside a database, and only one of its ten workloads uses images. RelBench~\cite{robinson2024relbench} evaluates ML models on relational data, but trains and predicts outside the database and includes no image data. UDFBench~\cite{foufoulas2025udfbench} compares UDF execution across engines, but only three of its 21 queries involve ML and none performs model inference. The evaluations that accompany individual systems, Raven~\cite{park2022end}, InferDB~\cite{salazar2024inferdb}, IMBridge~\cite{zhang2025mitigating}, Hydro~\cite{kakkar2024hydro}, and so on, each use a different set of datasets, models, queries, baselines, and hardware, with memory alone ranging from 80~GB to 256~GB across studies. No two of them are comparable, and none isolates the UDF execution design as the variable under study.

\noindent\textbf{Building such a benchmark is harder than it looks.}
Four difficulties shaped \SHIBA. First, realistic image-plus-metadata data, such as IDNet~\cite{xie2024idnet}, is not in a form that loads into a relational system. Second, for each system to be evaluated, the same query must be expressed in a different SQL dialects, using different UDF registration mechanisms and type systems. Third, a fair comparison requires two implementations per system: a naive one that any developer would write first, and an optimized one that uses every documented mechanism the system offers (input batching, model caching, data transfer, and parallelism), so that the benchmark measures the design rather than the developer. Fourth, latency alone does not explain results; attributing time to relational processing and model inference requires reconstructing wall-clock time from execution plans.

\noindent\textbf{Our work.}
We present \SHIBA (SQL Hybrid Inference BenchmArk), a benchmark for in-database inference over images and relational data. \SHIBA curates a subset of the IDNet synthetic driver's-license dataset~\cite{xie2024idnet} into relational form, with full demographic metadata, at 1k, 10k, and 100k unique documents, together with a synthetic toll-audit table that joins to it. On this data, ten query templates place one or two inference functions in \texttt{SELECT} list, CTE-based aggregation, behind a selective filter, over a join, and inside \texttt{WHERE}, \texttt{HAVING}, \texttt{ORDER BY}, \texttt{top-k} (\texttt{ORDER BY} and \texttt{LIMIT}) clauses; instantiated with four models of increasing weight---an XGBoost classifier over metadata, a lightweight CNN, ViT-tiny, and ResNet50, over document images---they yield 20 queries. We run every query with naive and optimized UDFs on five systems, at every data scale, on CPU and GPU.

\noindent\textbf{Key Observations.}
The evaluation yields several insights that, to our knowledge, have not been reported before:
\begin{itemize}[leftmargin=*]
    \item \textit{Inference time dominates and SQL time is negligible.}
    Inference accounts for 80--100\% of query time on scans, joins, and even \texttt{ORDER BY} queries; with a few exceptions such as \texttt{GROUP BY} keyed on the 400~KB image column. The UDF execution path, not the relational engine, decides performance.

    \item \textit{Which UDF mechanism matters depends on model weight.}
    Vectorized invocation (i.e., batching) gives 63$\times$ for the lightweight XGBoost model but 1.5$\times$ for the CNN; model caching (in PostgreSQL) gives at most 2$\times$ for XGBoost and the CNN but 6--10$\times$ for ResNet50 and ViT-tiny. The system ranking changes with the model accordingly.

    \item \textit{Out-of-process UDFs can better utilize the hardware, and they pay for it in serialization.}
    Spark and ClickHouse utilize hardware parallelism better for UDF execution, so they lead the CNN scans and gain most from a GPU; ClickHouse's text-over-pipe transfer then makes it 2.3--2.5$\times$ slower than Spark's Arrow transfer on the CNN joins.

    \item \textit{Optimizers mishandle UDFs across systems.}
    ClickHouse does not push a UDF predicate below a join; DuckDB evaluates a \texttt{HAVING} predicate on the ungrouped join output; Spark evaluates a UDF in \texttt{ORDER BY} twice; and only ClickHouse deduplicates a UDF repeated across clauses, which makes it up to 4--11$\times$ faster on those queries.

    \item \textit{UDF parallelism cannot be tuned independently of the engine.}
    PostgreSQL, DuckDB, and EvaDB run every UDF call in one interpreter, so neither 48 hardware threads nor a GPU is fully utilized; Spark and ClickHouse parallelize well, but only through indirect knobs, and on the GPU, the gain is bounded by the host-side decoding speed.

    \item \textit{No system dominates, and the leader changes with scale.}
    DuckDB is first on 12 of 20 queries at 1k, ClickHouse on 8 at 10k, and at 100k no system completes a heavy-model join within 1.5 hours. Only Spark and PostgreSQL run all 20 queries for 1k and 10k on CPU and GPU. But PostgreSQL never leads the performance for any of the queries.
\end{itemize}

\noindent\textbf{Contributions.}
In summary, this paper makes the following contributions:
\begin{enumerate}
    \item \textsc{SHIBA}, the first benchmark for SQL queries with embedded ML inference over image and relational data, comprising curated datasets at three scales, four AI models, ten query templates, and 20 queries expressed in five SQL dialects. (See Sec.~\ref{sec:benchmark}.)

    \item A design-space characterization of Python UDF inference in five database systems along 12 dimensions (See Sec.~\ref{sec:design-space}), together with naive and optimized UDF implementations for each system (See Sec.~\ref{sec:udf-implementations}). 

\item An extensive evaluation (Sec.~\ref{sec:experimental-setup} and \ref{sec:results}) across three data scales and CPU/GPU, with a
   decomposition of inference time
   (Sec.~\ref{sec:decomposition}), a database-free reference
   measurement of each model (Tab.~\ref{tab:models}) that separates what
   the model costs from what the system adds, and a quantified account
   of the developer effort each system demands
   (Tab.~\ref{tab:results-11}). From these we derive eight findings (Sec.~\ref{sec:results}) on
   which UDF mechanisms matter for which models, how optimizers
   mishandle UDFs, why GPU gains are bounded, and
   how systems scale, together with guidance on which system to choose
   (Sec.~\ref{sec:conclusion}).
\end{enumerate}

All datasets, models, queries, UDF implementations, and benchmark scripts are publicly available at \textcolor{blue}{\url{https://github.com/starfuryz2040/shiba}}.

%% file: related-works.tex
\section{Background}\label{sec:background}

We first define the class of queries \SHIBA targets and explain why their cost is dominated by the mechanics of UDF execution rather than by relational processing (Sec.~\ref{sec:inference-queries}). We then characterize the design space of Python-UDF inference across the five systems we study (Sec.~\ref{sec:design-space}). 

\subsection{Inference Queries over Images and Relational Data}
\label{sec:inference-queries}

An inference query is a SQL query in which one or more
predicates, projections, or ordering expressions invoke
an AI/ML model. Many systems support such queries~\cite{
szlang2025workload, bisong2019google, gaussml,
park2022end, armenatzoglou2022amazon, zhou2026cactusdb,
chowdhury2026inferf, zhang2025mitigating,
raasveldt2019duckdb, guan2023comparison,
luo2018scalable, boehm2016systemml, boehm2019systemds,
shaikhha2022functional, jungmair2023declarative,
DBLP:journals/pvldb/YuanJZTBJ21, tandel2026optbench,
snowflake_python_udf, snowpark_python_udf,
hellerstein2012madlib, postgresml,
sqlserver_native_scoring, sqlserver_predict,
nguyen2026medsqlx, zhou2024deepmapping,
guan2026deepmapping++, chowdhury2025exboost, wang2024texera}. In the identity-document setting that motivates \SHIBA, a query may score every document image with a fraud classifier (\textit{SELECT predict(image) FROM idnet}), restrict a join to documents the model flags (\textit{WHERE round(predict(image))=1}), keep only groups whose representative document is not suspicious (\textit{HAVING int(predict(image))=0}), or rank join results by model confidence (\textit{ORDER BY predict(image) DESC}). The model may consume unstructured data (an image) or structured columns (height, weight, eye color), and it may be lightweight (a 100-tree XGBoost ensemble) or heavy (a convolutional or transformer network that takes hundreds of milliseconds to load and tens of milliseconds to apply).

All five systems we study, and nearly every production engine, expose such models through user-defined functions written in Python. Python is the lingua franca of ML tooling, and a UDF lets the query optimizer treat inference as an ordinary scalar expression. The apparent uniformity ends there. Executing \textit{predict(image)} for a million rows requires the engine to decide where the Python interpreter runs, how rows reach it and results return, how many rows each invocation receives, whether the model stays resident between invocations, and whether the optimizer may reorder or push the UDF relative to other operators. Because model inference is one to three orders of magnitude more expensive per row than any relational operator in these queries, those decisions, not the join algorithm or the storage format, determine end-to-end latency. Sec.~\ref{sec:results} confirms this empirically: relational operators account for under 20\% of execution time in most of the queries.

Two consequences shape \SHIBA's design. First, a benchmark of inference queries must compare UDF execution designs, so each system is evaluated with a naive implementation, the straightforward Python function a developer writes first, and an optimized implementation that uses every documented mechanism the system offers. Second, because different mechanisms help different models, the benchmark must include both \textit{light} and \textit{heavy} models of different number of weights: batching amortizes per-call overhead, which dominates for lightweight models, whereas caching amortizes model loading, which dominates for heavy ones. 

\subsection{The Design Space of Python-UDF Inference}
\label{sec:design-space}

Tab.~\ref{tab:design-space} characterizes the five systems along twelve dimensions grouped into four blocks. We chose the systems because they are widely used or actively studied, support Python UDFs, and are open source; each also represents a distinct point in the design space.

\begin{table*}[tp]
\centering
\caption{\footnotesize{Design dimensions of Python-UDF inference across the five \SHIBA systems. The configuration we ran is in Sec.~\ref{sec:udf-implementations}.}}\label{tab:design-space}
\scriptsize
\setlength{\tabcolsep}{3pt}
\renewcommand{\arraystretch}{1.08}
\begin{tabularx}{\textwidth}{@{}c>{\raggedright\arraybackslash}p{0.10\textwidth}*{5}{>{\raggedright\arraybackslash}X}@{}}
\toprule
& \textbf{Dimension} & \textbf{Spark 4.0} & \textbf{PostgreSQL 18.6} & \textbf{EvaDB 0.3.9} & \textbf{DuckDB 1.4} & \textbf{ClickHouse 25.9} \\
\midrule

\multirow{3}{*}{\rotatebox[origin=c]{90}{\textbf{A. Query engine}}}
& Execution model & Staged DAG; Tungsten codegen; task per partition & Volcano, tuple-at-a-time & Batch-at-a-time; Cascades-style rule optimizer & Push-based vectorized (2,048-row vectors) & Block-based vectorized, SIMD \\ \addlinespace[2pt]

& Query parallelism & Executor thread pool, one task per partition & Single backend; parallel workers only for parallel-safe plans & Ray actors (optional); otherwise single process & Morsel-driven, all cores & Multi-threaded pipeline, all cores \\ \addlinespace[2pt]

& Storage of image column & External Parquet (binary/string) & Heap rows; large values TOASTed and detoasted per access & Delegated to Postgres backend & Single-file columnar, compressed & MergeTree columnar parts
\\
\midrule

\multirow{3}{*}{\rotatebox[origin=c]{90}{\textbf{B. UDF runtime}}}
& Process model & Out-of-process: JVM executor spawns Python workers (reused by default) & In-process: CPython embedded in each backend/worker process & In-process by default; separate Ray workers when Ray is enabled & In-process: engine threads call back into the host interpreter & Out-of-process: external Python process per block (\texttt{executable}) or persistent pool (\texttt{executable\_pool}) \\ \addlinespace[2pt]

& UDF threading vs. query threading & Decoupled: one Python worker per running task; parallelism = concurrent tasks & Coupled: one interpreter per backend & Coupled unless Ray dispatches batches to workers & Coupled and serialized: the GIL serializes UDF calls from engine threads & Decoupled: one pooled subprocess per pipeline thread, capped by \texttt{pool\_size} \\ \addlinespace[2pt]

& Where parallelism can come from & Across rows: concurrent workers &  Within a call: library intra-op threads & Within a call: library intra-op threads & Within a call: library intra-op threads & Across rows: pooled workers \\
\midrule

\multirow{3}{*}{\rotatebox[origin=c]{90}{\textbf{C. Data movement}}}
& Transfer channel & TCP loopback socket, JVM\ensuremath{\leftrightarrow}Python & None (same address space) & None, or Ray object store with Ray & None (same address space) & stdin/stdout pipes \\ \addlinespace[2pt]

& Serialization & Naive: pickle rows; optimized: Arrow record batches (zero-copy) & Datum\ensuremath{\rightarrow}Python object conversion per value & Pandas DataFrame per batch & Naive: per-row Python objects; optimized: Arrow vectors (zero-copy) & Text format (TabSeparated) per row, both directions \\ \addlinespace[2pt]

& Invocation granularity & Naive: 1 row/call; optimized: \texttt{maxRecordsPerBatch} rows & Always 1 row/call & Executor-chosen batch, sized by \texttt{batch\_mem\_size} & Naive: 1 row/call; optimized: 1 vector (2,048 rows)/call & Block-sized chunk per call with \texttt{send\_chunk\_header} \\
\midrule

\multirow{4}{*}{\rotatebox[origin=c]{90}{\textbf{D. State and optimizer}}}
& Model lifetime & Per Python worker process; reloaded per session (for both naive and optimized)& Per backend session via GD/SD (naive: reload per call) & Loaded once in setup() for the function object's life  (for both naive and optimized)& Per registered closure; reloaded per connection (for both naive and optimized) & executable: reload per invocation (for naive); executable\_pool: per pooled process (for optimized) \\ \addlinespace[2pt]

& UDF definition persistence & Session only & Catalog (CREATE FUNCTION) & Catalog (CREATE FUNCTION) & Connection only & Server config (XML) \\ \addlinespace[2pt]

& Optimizer knowledge of UDF & Opaque; no cost model; UDF re-executed in ORDER BY plans & COST/ROWS hints; IMMUTABLE/PARALLEL SAFE; filter pushdown around UDF & Cost- and selectivity-aware predicate reordering; function-output cache & Opaque; HAVING predicate evaluated below the aggregate & Opaque; no pushdown of UDF filters below joins; deduplicates repeated UDF across clauses \\ 

\bottomrule
\end{tabularx}
\end{table*}

\noindent\textbf{Query engine (block A).} The engines span the classical execution models: tuple-at-a-time Volcano iteration in PostgreSQL \cite{postgresqldb}, vectorized push-based execution in DuckDB \cite{raasveldt2019duckdb} and ClickHouse \cite{schulze2024clickhouse}, staged DAG execution with code generation in Spark \cite{armbrust2015spark}, and batch-at-a-time execution with a rule-based optimizer in EvaDB \cite{kakkar2023eva,evadb_optimization}. They determine how many rows can be presented to a UDF per unit time, but not how fast the UDF consumes them. Storage of the image column matters more than expected, e.g., PostgreSQL's TOAST mechanism detoasts each 400 KB base64 value on every access.

\noindent\textbf{UDF runtime (block B).} The central distinction is whether Python runs in-process (PostgreSQL, DuckDB, EvaDB) or out-of-process (Spark, ClickHouse). In-process execution avoids data copies but couples UDF parallelism to the engine's process model: PostgreSQL gets one interpreter per backend, EvaDB one per process, and DuckDB's morsel-driven threads can only call into one host interpreter, which the Global Interpreter Lock (GIL) serializes, so adding engine threads cannot add concurrent UDF calls. Out-of-process execution decouples the two: Spark runs one Python worker per concurrent task and ClickHouse one pooled subprocess per pipeline thread, but every row must then cross a process boundary. This decides where parallelism can come from. The decoupled systems parallelize across rows, with as many UDF calls in flight as they have workers; the in-process systems can parallelize only within a call, through the model library's own intra-op threads. The two sources are not interchangeable: across-row parallelism amortizes fixed per-call cost and scales with the number of workers, whereas intra-op parallelism helps only when a single forward pass is large enough to split, and does nothing for a lightweight model. How many workers and threads each system actually ran with is a configuration choice, given in Sec.~\ref{sec:udf-implementations}.

\noindent\textbf{Data movement (block C).} Crossing the process boundary is where designs diverge most. Spark's naive path pickles rows over a loopback socket; its optimized path streams Arrow record batches that the Python side reads without copying. ClickHouse serializes every value to text and back through a pipe. In-process systems avoid the channel but still pay a per-value transformation (PostgreSQL) unless they hand Python a zero-copy Arrow view of an engine vector (DuckDB's Arrow-typed UDFs). Invocation granularity compounds these costs, and it varies by three orders of magnitude across the systems: PostgreSQL always calls the UDF once per row; DuckDB's Arrow UDF receives one 2,048-row vector hardcoded by the system; ClickHouse's pooled worker receives one block of inputs; Spark's Pandas UDF receives a configurable number of rows; and EvaDB's executor chooses its own batch adaptively. 

\noindent\textbf{State and optimizer (block D).} Whether a model survives between invocations, sessions, and processes decides whether a 200 ms load is paid once or a million times. PostgreSQL's global dictionary (GD) and EvaDB's \texttt{setup()} keep the model resident for a session; Spark and DuckDB re-register UDFs per session or connection, so the model reloads with them; ClickHouse's default \texttt{executable} type reloads a model per invocation unless the \texttt{executable\_pool} type is used. The optimizer's ability to co-optimize UDFs and SQL also matters. PostgreSQL accepts cost and volatility hints and will push filters around a UDF; EvaDB's optimizer reorders predicates by measured UDF cost and selectivity \cite{kakkar2024hydro}; the remaining engines treat the UDF as an opaque expression, and issues identified by this study include: ClickHouse does not push a UDF predicate below a join but is the only system that deduplicates a UDF repeated across clauses/operators, DuckDB evaluates a HAVING predicate on the ungrouped join output, and Spark evaluates the UDF twice when it appears in ORDER BY.

%% file: benchmark-design.tex
\section{The \SHIBA Benchmark}\label{sec:benchmark}

\SHIBA consists of two relations at three scales (Sec.~\ref{sec:datasets}), four models of increasing weight (Sec.~\ref{sec:models}), ten query templates instantiated as 20 queries (Sec.~\ref{sec:templates}), the naive and optimized UDF implementations per model and system (Sec.~\ref{sec:udf-implementations}), and the measurements (Sec.~\ref{sec:measurement}). 

\subsection{Datasets}
\label{sec:datasets}
\noindent\textbf{Identity documents.} \SHIBA builds on IDNet \cite{xie2024idnet}, a synthetic identity-document collection generated with few-shot, quality-driven techniques to support fraud-detection research without exposing real personal data, covering $20$ countries and regions. IDNet distributes each document as an image together with JSON metadata describing the printed fields; fraudulent documents carry additional metadata identifying the manipulation. We select 1,000, 10,000, and 100,000 distinct images from IDNet and curate them into the idnet-1k, idnet-10k, and idnet-100k relations of the same schema as illustrated in Tab.~\ref{tab:idnet-schema}, through a three-stage pipeline. The bronze stage flattens the JSON files and base64-encodes each image into three CSV files (metadata, images, fraud metadata) loaded as Parquet with Spark.
The silver stage joins the three files, drops fields irrelevant to inference, and produces the training set for the models of Sec.~\ref{sec:models}. The gold stage loads the silver output into each system under test. As shown in Tab.~\ref{tab:idnet-schema}, every column except imageData, prelabeled\_fraud, height\_inches, and weight\_lbs is a string, consistent with the string-heavy schemas observed in production analytic workloads \cite{szlang2025workload,van2024tpc}. Images average 410 KB as base64 text, so imageData accounts for over 99\% of the relation's bytes.

\begin{table}[tp]\centering
\caption{\footnotesize Schema and statistics of idnet (values for the 1k scale; the 10k and 100k scales preserve the fraud ratio and value distributions)}\label{tab:idnet-schema}
\scriptsize\setlength{\tabcolsep}{2pt}\renewcommand{\arraystretch}{1.15}
\begin{tabularx}{\columnwidth}{@{}*{4}{>{\raggedright\arraybackslash}X}@{}}\toprule

\textbf{Column} & \textbf{Type} & \textbf{Description} & \textbf{Statistics} \\\midrule

id & string & Document identifier & length 18--43 \\ \addlinespace[2pt]

imageData & string & Base64-encoded license image & mean 410 KB \\ \addlinespace[2pt]

prelabeled\_fraud & int & 1 if fraudulent & mean 0.19 \\ \addlinespace[2pt]

persona\_name, address & string & Printed name and address & length 5--19, 5--55 \\ \addlinespace[2pt]

birthday, issue\_date & string & ISO dates & length 8--10 \\ \addlinespace[2pt]

gender, ethnicity, class & string & Printed categorical fields & 1--6 chars \\ \addlinespace[2pt]

eye\_color, hair\_color & string & Printed categorical fields & 3--5 chars \\ \addlinespace[2pt]

is\_donor, is\_veteran & string & Printed flags & 4--5 chars \\ \addlinespace[2pt]

license\_number & string & Join key to tolltable & length 5--9 \\ \addlinespace[2pt]

height\_inches & int & Normalized height & mean 72.2, sd 10.0 \\ \addlinespace[2pt]

weight\_lbs & int & Normalized weight & mean 161.1, sd 38.1 \\ \addlinespace[2pt]

\bottomrule\end{tabularx}\end{table}

\noindent\textbf{Toll audit records.} To exercise joins whose output cardinality exceeds the input, \SHIBA adds tolltable, a synthetic relation of toll-booth observations keyed by license\_number (Tab.~\ref{tab:toll-schema}). It is generated after idnet is loaded by taking the distinct license numbers, replicating each 2-10 times, and filling the remaining columns with the Faker library \cite{faker}; the driver attributes (driver\_hair\_color, driver\_eye\_color, driver\_weight) are drawn independently of idnet so that the XGBoost model of Sec.~\ref{sec:models} receives features from both relations. 

\begin{table}[tp]\centering
\caption{\footnotesize Schema of tolltable}\label{tab:toll-schema}
\scriptsize\setlength{\tabcolsep}{2pt}\renewcommand{\arraystretch}{1.15}
\begin{tabularx}{\columnwidth}{@{}*{4}{>{\raggedright\arraybackslash}X}@{}}\toprule

\textbf{Column} & \textbf{Type} & \textbf{Column} & \textbf{Type} \\\midrule

license\_\allowbreak number & string & pass\_\allowbreak device\_\allowbreak type & string \\ \addlinespace[2pt]

photo\_\allowbreak id & string & driver\_\allowbreak hair\_\allowbreak color & string \\ \addlinespace[2pt]

timestamp & string & driver\_\allowbreak eye\_\allowbreak color & string \\ \addlinespace[2pt]

toll\_\allowbreak id & string & driver\_\allowbreak weight & string \\ \addlinespace[2pt]

speed & string & toll\_\allowbreak amount\_\allowbreak usd & decimal \\ \addlinespace[2pt]

\bottomrule\end{tabularx}\end{table}

\noindent\textbf{Scales.} \SHIBA provides idnet at 1k, 10k, and 100k documents, each a distinct sample of the IDNet stratified to preserve the 20\% fraud ratio; no scale is produced by replication, so caches see distinct images at every scale. The tolltable scales with it to 5k, 50k, and 500k rows. 

\noindent\textbf{System-specific loading.} The gold stage is uniform for Spark (Parquet copied as-is) and DuckDB (Parquet read through CREATE TABLE AS SELECT), and requires a CSV export and SQLAlchemy load for PostgreSQL. EvaDB's default SQLite backend failed on the image column, so we configure EvaDB to use PostgreSQL as its structured-data backend and load through EvaDB's CREATE TABLE AS after declaring the schema manually. 

\subsection{Models}
\label{sec:models}

\begin{table}[t]
\caption{\footnotesize Measured cost of the four models outside any database: one Python
process. Per-row cost
includes decode and preprocessing; model load is inside the timed total, once
per query. CPU: intra-op parallelism 48 (all
hardware threads), 1k documents. GPU: A10, 8 host threads, at 1k, 10k and 100k
documents. Batched = one call per 2,048 rows (XGBoost) or 64 rows (image
models); 1 row/call = one call per row. All values in ms per row.}
\label{tab:models}
\centering\scriptsize\setlength{\tabcolsep}{3pt}
\begin{tabular}{lr rr rr rr rr}
\toprule
 & & \multicolumn{2}{c}{CPU, 1k} & \multicolumn{2}{c}{GPU, 1k} & \multicolumn{2}{c}{GPU, 10k} & \multicolumn{2}{c}{GPU, 100k} \\
\cmidrule(lr){3-4}\cmidrule(lr){5-6}\cmidrule(lr){7-8}\cmidrule(lr){9-10}
Model & Params & batch. & 1 row & batch. & 1 row & batch. & 1 row & batch. & 1 row \\
\midrule
XGBoost  & 100 trees & 0.13 & 8.6   & 0.007 & 4.7  & 0.003 & 4.8  & 0.014 & 4.8  \\
CNN      & 2.49M     & 28.3 & 43.3  & 16.8  & 16.8 & 16.6  & 16.7 & 16.5  & 16.8 \\
ViT-tiny & 5.7M      & 31.1 & 73.5  & 14.8  & 17.1 & 14.6  & 17.0 & 14.3  & 16.6 \\
ResNet50 & 25.6M     & 50.2 & 267.6 & 15.4  & 17.1 & 15.1  & 17.2 & 14.9  & 17.1 \\
\bottomrule
\end{tabular}
\end{table}

\SHIBA fixes a set of trained models so that inference cost, not model quality, is the variable under study. All models emit a fraud prediction score, with 0.0 for non-fraud, and 1.0 for fraud. Models are trained once and frozen; the same weight files are loaded by every system.

\textbf{XGBoost} \cite{chen2016xgboost}: 100 trees of depth 3 over the nine structured columns (gender, ethnicity, class, eye\_color, hair\_color, is\_donor, is\_veteran, height\_inches, weight\_lbs), or their tolltable counterparts in join queries.

\textbf{CNN} (\#Parameters: 2.49M): a 22-layer PyTorch convolutional neural network with five Conv2d--ReLU--MaxPool2d blocks (channels 3\ensuremath{\rightarrow}6\ensuremath{\rightarrow}\ldots{}\ensuremath{\rightarrow}96, kernel 3), followed by Flatten, Linear(96\ensuremath{\cdot}11\ensuremath{\cdot}18, 128), ReLU, BatchNorm1d, Linear(128, 2), and Softmax, trained on the 1k silver training set.

\textbf{ViT-tiny} \cite{dosovitskiy2021vit, touvron2021deit} (\#Parameters: 5.7M): A small vision transformer model, ImageNet-pretrained and fine-tuned on the 1k silver training set.

\textbf{ResNet50} \cite{he2016resnet} (\#Parameters: 25.6M): ImageNet-pretrained, fine-tuned on the 1k silver training set. 

Tab.~\ref{tab:models} gives each model’s cost measured outside any database. Per row, XGBoost costs 0.13~ms batched and 8.6~ms row-at-a-time; the three image models cost 28--50~ms batched and 43--268~ms row-at-a-time on CPU, and 15--17~ms on the GPU regardless of model, because decode and preprocessing, not the forward pass, set the floor there. Batching alone, with the model resident, buys 63$\times$ for XGBoost, 1.5$\times$ for the CNN, 2.4$\times$ for ViT-tiny and 5.3$\times$ for ResNet50. 

\subsection{Query Templates and Queries}
\label{sec:templates}
\SHIBA's ten templates place the inference function in every SQL clause in which a prediction is meaningful, and combine it with the relational constructs that dominate production analytics \cite{szlang2025workload}: projection, aggregation, filtering, joins, grouping, and sorting. Each template is instantiated with an image model and, where the template has structured inputs, with XGBoost, giving the 20 queries of Tab.~\ref{tab:query-templates}. 

\begin{table*}[tp]\centering
\caption{\footnotesize Query templates and queries. XGB, CNN, R50, and ViT denote the XGBoost, customized CNN, ResNet50, and ViT-tiny image models.}\label{tab:query-templates}
\scriptsize\setlength{\tabcolsep}{4pt}\renewcommand{\arraystretch}{1.15}
\begin{tabularx}{\textwidth}{@{}
  >{\raggedright\arraybackslash}p{0.045\textwidth}
  >{\raggedright\arraybackslash\hsize=0.85\hsize}X
  >{\raggedright\arraybackslash\hsize=0.85\hsize}X
  >{\raggedright\arraybackslash\hsize=1.45\hsize}X
  >{\raggedright\arraybackslash\hsize=0.85\hsize}X
@{}}\toprule

\textbf{Template} & \textbf{Inference placement} & \textbf{Relational constructs} & \textbf{Intent} & \textbf{Queries (model)} \\\midrule

T1 & SELECT & scan & Score every document & Q1 (CNN), Q3 (XGB) \\ \addlinespace[2pt]

T2 & SELECT in CTE & CTE, GROUP BY, COUNT & Count predicted fraud per gender & Q2 (CNN), Q4 (XGB) \\ \addlinespace[2pt]

T3 & SELECT in CTE & CTE, WHERE, GROUP BY & Score only documents matching a 50\%-selective filter & Q5 (CNN) \\ \addlinespace[2pt]

T4 & SELECT, two models & JOIN, GREATEST & Combine image and toll-record evidence per observation & Q6 (CNN+XGB), Q17 (R50+XGB), Q18 (ViT+XGB) \\ \addlinespace[2pt]

T5 & SELECT & JOIN & Score each join output & Q7 (CNN), Q8 (XGB) \\ \addlinespace[2pt]

T6 & WHERE & JOIN & Return only join outputs the model does not flag & Q9 (CNN), Q10 (XGB) \\ \addlinespace[2pt]

T7 & HAVING & CTE, JOIN, GROUP BY & Keep only groups whose document the model does not flag & Q11 (CNN), Q12 (XGB) \\ \addlinespace[2pt]

T8 & ORDER BY & JOIN & Rank join outputs by prediction & Q13 (CNN), Q14 (XGB) \\ \addlinespace[2pt]

T9 & ORDER BY, LIMIT & JOIN, top-$k$ & Return the 100 join outputs with the highest fraud score & Q15 (R50), Q16 (ViT) \\ \addlinespace[2pt]

T10 & SELECT and WHERE (same UDF) & scan & Score every document and return only those documents that the model does not flag
& Q19 (R50), Q20 (ViT) 
\\ \addlinespace[2pt]

\bottomrule\end{tabularx}\end{table*}

Listing 1 shows Q11 as an example, which nests the CNN prediction in a HAVING clause over a grouped join. The remaining queries are given in the Appendix of our extended technical report~\cite{oscarson2026shiba}.

\begin{lstlisting}[caption={\footnotesize Q11 (Template T7, CNN)},label={lst:q11}]
WITH cte AS (
  SELECT lst.imageData, lst.gender, lst.eye_color, jd.driver_hair_color
  FROM idnet AS lst JOIN tolltable AS jd
    ON lst.license_number = jd.license_number)
SELECT imageData, gender, eye_color, COUNT(driver_hair_color) AS count_hair
FROM cte
GROUP BY imageData, gender, eye_color
HAVING round(predict_udf(imageData)) = 0;
\end{lstlisting}

Not every system can express every query. EvaDB does not support common table expressions (CTE) or nested queries, so it runs only Q1, Q3, Q6--Q10, and Q17-Q20. All other systems can express all 20 queries.

\subsection{UDF Implementations and Configuration}
\label{sec:udf-implementations}

Because SHIBA compares UDF execution designs, the effort embodied in
each UDF must be held constant across systems. We therefore fix two
implementation levels per model and system. Model weights,
preprocessing code and inference code are identical at both levels
and across systems; only the mechanisms listed below differ.

\noindent
\textbf{Naive.} The function a developer following the system's own
UDF example writes: one row's inputs in, one prediction out, default
engine configuration, and no decorators, attributes or parameters
beyond what is required for the function to be callable from SQL.
Where the model lives at this level is decided by the example, not by
us, and it differs: PostgreSQL's PL/Python example is a stateless
function, so the naive UDF loads the model inside the body on every
call; ClickHouse's default \texttt{executable} type starts a fresh
process per data block (default block size 1~MB), so the model is
reloaded per block; Spark's broadcast variable is unpacked once per
Python worker, DuckDB's function captures the model from its
enclosing scope at registration, and EvaDB's interface requires a
\texttt{setup()} method, so in these three systems the model is
resident for the session at both \textit{Naive} and \textit{Optimized} levels. Consequently, the naive level
pays model loading in PostgreSQL and ClickHouse only, and the
naive-to-optimized speedups of Sec.~\ref{sec:results} contain a model caching component
only for those two systems.

\noindent
\textbf{Optimized.} We extend the naive function with mechanisms that 
the system documents for UDF performance:

\emph{Spark.} The row-at-a-time \texttt{udf} is replaced by
\texttt{@pandas\_udf} over Arrow record batches, with
\texttt{maxRecordsPerBatch} set from the cache size; one Python worker
per hardware thread, and the model libraries' intra-op parallelism
set to~1 (\texttt{OMP\_NUM\_THREADS=1} for neural networks, \texttt{nthread=1} for XGboost). The
model stays per worker per session, as at the naive level.

\emph{PostgreSQL.} PL/Python has no batching API. The model is loaded
once per backend session into the global dictionary (GD) instead of
per call; the function is declared \texttt{IMMUTABLE} and
\texttt{PARALLEL SAFE} to let the planner reorder it; and intra-op
parallelism is set to~8, the best setting on our platform (the naive
level uses the libraries' default, all available cores).

\emph{EvaDB.} \texttt{batchable=True}  and \texttt{cacheable=True} (for computation caching);
the executor chooses the batch size. The model is loaded in
\texttt{setup()} at both levels, and the libraries' default intra-op
parallelism is used at both.

\emph{DuckDB.} The function is registered with \texttt{type='arrow'},
which delivers one 2,048-row vector per call as zero-copy Arrow data
in place of one Python object per row. The model is loaded once in
the enclosing scope at both levels, and default
intra-op parallelism at both levels.

\emph{ClickHouse.} The per-block \texttt{executable} type is replaced
by an \texttt{executable\_pool} of persistent workers, one per
hardware thread, with \texttt{send\_chunk\_header} enabled, so each
worker loads the model once at start-up and runs one forward pass per
block; intra-op parallelism set to~1.

\subsection{Measurement}
\label{sec:measurement}


\noindent\textbf{Execution protocol.} Each query runs in a fresh connection so that no system benefits from residual state, and the connection is closed afterward to release resources. For systems whose UDFs do not persist across sessions (Spark, DuckDB), the UDF is registered on every connection; registration time is excluded from the measurement of query latency. For 1k and 10k scales, each query is executed ten times; we report the mean and standard deviation. For the 100k scale, we run each query three times, and treat a run that exceeds 1.5 hours as a failure. For each query, before the multiple timed runs, one untimed run warms the operating-system page cache.


\noindent\textbf{Plan deconstruction.} To attribute latency to disk, relational operators, and inference, each query is re-executed once with plan instrumentation enabled and its executed plan captured. From the plan we extract total time (wall clock) and inference time (time attributed to the Python UDF), and define SQL time as the remainder. PostgreSQL (EXPLAIN ANALYZE with track\_functions), DuckDB (EXPLAIN ANALYZE), and ClickHouse (system.query\_log and system.processors\_profile\_log) report these quantities directly in wall time. Spark reports per-task metrics rather than wall time. EvaDB UDF execution time is obtained through our own instrumentation by adding timestamps to UDFs. 


%% file: experiment-setup.tex
\section{Experimental Setup}
\label{sec:experimental-setup}

\noindent\textbf{Environments.}
We mainly demonstrate \SHIBA on 
a server equipped with 2$\times$ Xeon Silver 4310 (24 physical cores, 48 hardware threads), 125\, GB RAM, and 2$\times$ Nvidia A10 GPU processors (only one is used), installing Ubuntu 24.04.  

\noindent\textbf{Software.}
We installed the following database systems:
PySpark 4.0.1 with OpenJDK 21 via \texttt{pip};
PostgreSQL 18.6 with \texttt{plpython3u} via \texttt{apt};
EvaDB 0.3.9 and DuckDB 1.4.1 via \texttt{pip};
ClickHouse 25.9.3.48 from the vendor repository, without
ClickHouse Keeper since the installation is single-node.
EvaDB is configured to use the PostgreSQL instance as its
structured-data backend.
The Python environment shared by all UDFs pins
pandas 1.3.5, NumPy 1.26.4, scikit-learn 1.7.2,
XGBoost 3.0.5, and PyTorch 2.9.1, with CUDA 12.8.

%% file: results.tex
%

\section{Results}\label{sec:results}

We organize the results around four questions:

\begin{itemize}[leftmargin=*]
\item \textbf{RQ1.} Does any system dominate, and does the answer change with data scale (Sections~\ref{sec:overview},  \ref{sec:scaling})?
\item \textbf{RQ2.} Which UDF mechanism (batching, caching, parallelism, transfer, co-optimization with SQL) matters, and for which model (Sections~\ref{sec:model-weight}, \ref{sec:naive-vs-opt})?
\item \textbf{RQ3.} How do query optimizer and hardware (CPU vs.\ GPU) change the ranking (Sections~\ref{sec:placement}, \ref{sec:gpu})?
\item \textbf{RQ4.} Which part dominates the query latency (Sec.~\ref{sec:decomposition})?
\end{itemize}

\subsection{Overview}\label{sec:overview}

\begin{table}[!t]\centering
\caption{\footnotesize Latency in seconds (mean\,$\pm$\,s.d.), optimized UDFs, 10k scale, CPU. Best per query in bold; second best underlined.}\label{tab:reference-latency}
\scriptsize\setlength{\tabcolsep}{2pt}\renewcommand{\arraystretch}{1.12}
\begin{tabularx}{\columnwidth}{@{}l*{5}{>{\centering\arraybackslash}X}@{}}\toprule
Query & Spark & PostgreSQL & EvaDB & DuckDB & ClickHouse \\\midrule
Q1 & \underline{100\,$\pm$\,8.3} & 256\,$\pm$\,9.5 & 197\,$\pm$\,6.2 & 992\,$\pm$\,25 & \textbf{49\,$\pm$\,2.1} \\
Q2 & \underline{110\,$\pm$\,9.1} & 252\,$\pm$\,8.8 & --- & 724\,$\pm$\,18 & \textbf{49\,$\pm$\,2.1} \\
Q3 & 12\,$\pm$\,1.0 & 55.6\,$\pm$\,0.22 & 15.7\,$\pm$\,0.40 & \textbf{$<$1} & \underline{1.5\,$\pm$\,1.3} \\
Q4 & 12\,$\pm$\,1.0 & 55.6\,$\pm$\,0.39 & --- & \textbf{$<$1} & \underline{1.5\,$\pm$\,1.2} \\
Q5 & \underline{57\,$\pm$\,4.7} & 148\,$\pm$\,10 & --- & 270\,$\pm$\,6.8 & \textbf{25\,$\pm$\,1.3} \\
Q6 & \textbf{544\,$\pm$\,45} & 2,052\,$\pm$\,41 & 1,427\,$\pm$\,11 & 4,046\,$\pm$\,102 & \underline{1,272\,$\pm$\,48} \\
Q7 & \textbf{510\,$\pm$\,42} & 1,646\,$\pm$\,62 & 1,430\,$\pm$\,16 & T/O & \underline{1,293\,$\pm$\,49} \\
Q8 & 66\,$\pm$\,5.5 & 421\,$\pm$\,1.8 & \textbf{15.7\,$\pm$\,1.1} & \underline{53\,$\pm$\,1.3} & 101\,$\pm$\,9.7 \\
Q9 & \textbf{110\,$\pm$\,6.9} & 256\,$\pm$\,9.4 & \underline{207\,$\pm$\,6.3} & 973\,$\pm$\,24 & 1,187\,$\pm$\,45 \\
Q10 & 76\,$\pm$\,6.3 & 430\,$\pm$\,5.9 & \textbf{17.3\,$\pm$\,0.26} & \underline{61\,$\pm$\,1.5} & 82\,$\pm$\,3.2 \\
Q11 & \underline{107\,$\pm$\,8.9} & 264\,$\pm$\,11 & --- & 4,235\,$\pm$\,107 & \textbf{71\,$\pm$\,2.8} \\
Q12 & 44\,$\pm$\,3.7 & 353\,$\pm$\,1.0 & --- & \underline{7\,$\pm$\,0.18} & \textbf{3.2\,$\pm$\,1.3} \\
Q13 & \underline{1,491\,$\pm$\,124} & 1,822\,$\pm$\,43 & --- & 1,797\,$\pm$\,45 & \textbf{1,337\,$\pm$\,56} \\
Q14 & 310\,$\pm$\,26 & 413\,$\pm$\,3.1 & --- & \textbf{116\,$\pm$\,2.9} & \underline{126\,$\pm$\,6.2} \\
Q15 & 2,540\,$\pm$\,57 & \underline{2,450\,$\pm$\,11} & --- & \textbf{1,698\,$\pm$\,42} & OOM \\
Q16 & 1,131\,$\pm$\,26 & 1,450\,$\pm$\,1.7 & --- & \textbf{616\,$\pm$\,16} & \underline{867\,$\pm$\,35} \\
Q17 & 2,485\,$\pm$\,57 & 3,063\,$\pm$\,71 & \underline{2,360\,$\pm$\,11} & \textbf{1,717\,$\pm$\,43} & 3,322\,$\pm$\,125 \\
Q18 & 1,146\,$\pm$\,26 & 1,910\,$\pm$\,28 & 1,147\,$\pm$\,8.2 & \textbf{618\,$\pm$\,16} & \underline{976\,$\pm$\,37} \\
Q19 & 776\,$\pm$\,17 & 766\,$\pm$\,10 & \underline{495\,$\pm$\,5.1} & 770\,$\pm$\,19 & \textbf{122\,$\pm$\,5.1} \\
Q20 & 343\,$\pm$\,8.3 & 446\,$\pm$\,0.73 & \underline{341\,$\pm$\,1.3} & 385\,$\pm$\,10 & \textbf{32\,$\pm$\,1.5} \\
\bottomrule\end{tabularx}
\par\smallskip\raggedright\scriptsize
--- = not expressible in the system; T/O = exceeded the 1.5-hour limit; OOM = out of memory.  DuckDB completes Q3 and Q4 in under one second with correct results.
\end{table}

\begin{table}[!t]\centering
\caption{\footnotesize Latency in seconds (mean\,$\pm$\,s.d.), optimized UDFs, 1k scale, CPU. Best per query in bold; second best underlined.}\label{tab:latency-1k}
\scriptsize\setlength{\tabcolsep}{2pt}\renewcommand{\arraystretch}{1.12}
\begin{tabularx}{\columnwidth}{@{}l*{5}{>{\centering\arraybackslash}X}@{}}\toprule
Query & Spark & PostgreSQL & EvaDB & DuckDB & ClickHouse \\\midrule
Q1 & \textbf{21\,$\pm$\,4.7} & 30.3\,$\pm$\,0.53 & \underline{22\,$\pm$\,0.20} & 25\,$\pm$\,0.62 & 32\,$\pm$\,1.5 \\
Q2 & \textbf{22\,$\pm$\,5.0} & 30.8\,$\pm$\,0.53 & --- & \underline{24\,$\pm$\,0.59} & 35\,$\pm$\,1.7 \\
Q3 & 14\,$\pm$\,4.3 & 6.5\,$\pm$\,0.07 & \underline{1.4\,$\pm$\,0.22} & \textbf{0.05\,$\pm$\,0.01} & 2.4\,$\pm$\,0.54 \\
Q4 & 15\,$\pm$\,4.5 & 6.5\,$\pm$\,0.04 & --- & \textbf{0.05\,$\pm$\,0.01} & \underline{2.6\,$\pm$\,0.58} \\
Q5 & 20\,$\pm$\,5.1 & \underline{18.1\,$\pm$\,0.22} & --- & \textbf{14\,$\pm$\,0.35} & 23\,$\pm$\,1.7 \\
Q6 & \textbf{69\,$\pm$\,5.7} & 214\,$\pm$\,3.8 & 147\,$\pm$\,1.7 & 155\,$\pm$\,4.2 & \underline{129\,$\pm$\,5.0} \\
Q7 & \textbf{66\,$\pm$\,5.6} & 170\,$\pm$\,5.4 & 147\,$\pm$\,0.79 & 158\,$\pm$\,4.0 & \underline{127\,$\pm$\,4.8} \\
Q8 & 29\,$\pm$\,4.5 & 43.7\,$\pm$\,0.97 & \underline{6.7\,$\pm$\,0.22} & \textbf{4\,$\pm$\,0.15} & 13\,$\pm$\,0.57 \\
Q9 & 35\,$\pm$\,5.7 & 30.5\,$\pm$\,1.3 & \underline{27.1\,$\pm$\,0.46} & \textbf{24\,$\pm$\,0.59} & 123\,$\pm$\,4.7 \\
Q10 & 30\,$\pm$\,4.9 & 42.7\,$\pm$\,0.33 & \underline{6.9\,$\pm$\,0.28} & \textbf{4\,$\pm$\,0.13} & 9.7\,$\pm$\,0.92 \\
Q11 & 34\,$\pm$\,5.6 & \underline{31.2\,$\pm$\,0.77} & --- & 158\,$\pm$\,4.8 & \textbf{11\,$\pm$\,1.2} \\
Q12 & 29\,$\pm$\,5.1 & 37.8\,$\pm$\,0.20 & --- & \textbf{0.14\,$\pm$\,0.11} & \underline{5.1\,$\pm$\,1.2} \\
Q13 & \textbf{110\,$\pm$\,5.6} & 170\,$\pm$\,4.6 & --- & 154\,$\pm$\,3.8 & \underline{131\,$\pm$\,4.9} \\
Q14 & 37\,$\pm$\,5.4 & 42.2\,$\pm$\,0.86 & --- & \textbf{6\,$\pm$\,0.23} & \underline{16\,$\pm$\,0.83} \\
Q15 & 280\,$\pm$\,9.5 & \underline{258\,$\pm$\,2.2} & --- & \textbf{187\,$\pm$\,5.4} & 311\,$\pm$\,12 \\
Q16 & 135\,$\pm$\,5.9 & 151\,$\pm$\,0.22 & --- & \textbf{87\,$\pm$\,2.1} & \underline{90\,$\pm$\,3.7} \\
Q17 & 309\,$\pm$\,8.1 & 312\,$\pm$\,4.7 & \underline{192\,$\pm$\,0.50} & \textbf{186\,$\pm$\,4.6} & 320\,$\pm$\,12 \\
Q18 & 150\,$\pm$\,6.5 & 200\,$\pm$\,1.0 & 104\,$\pm$\,0.05 & \textbf{90\,$\pm$\,2.4} & \underline{92\,$\pm$\,3.6} \\
Q19 & 106\,$\pm$\,5.7 & \underline{81.1\,$\pm$\,3.9} & \textbf{62.8\,$\pm$\,2.4} & 83\,$\pm$\,2.1 & 93\,$\pm$\,3.6 \\
Q20 & 48\,$\pm$\,4.5 & 47.4\,$\pm$\,0.36 & \underline{32.5\,$\pm$\,0.05} & 42\,$\pm$\,1.2 & \textbf{25\,$\pm$\,1.2} \\
\bottomrule\end{tabularx}
\par\smallskip\raggedright\scriptsize
--- = not expressible in the system. 
\end{table}

Tab.~\ref{tab:reference-latency} and Tab.~\ref{tab:latency-1k} show the latencies for 10k and 1k, respectively. (100k results will be presented in Sec.~\ref{sec:scaling}.) Key observations include:

\noindent\textbf{No system is fastest overall, and the leader changes with scale.} At 1k (Tab.~\ref{tab:latency-1k}) DuckDB is first on 12 of 20 queries and the five systems are within 1.5\ensuremath{\times} of each other on the CNN scan (Q1: 21--32 s). At 10k (Tab.~\ref{tab:reference-latency}) the spread on the same query is 20\ensuremath{\times} (ClickHouse 49 s, Spark 100, EvaDB 197, PostgreSQL 256, DuckDB 992, for Q1) and the ranking inverts: ClickHouse is first on eight queries (the CNN scans Q1, Q2, Q5; HAVING Q11, Q12; ORDER BY Q13; and the repeated-UDF queries Q19, Q20) and second on seven; DuckDB keeps the XGBoost scans (Q3, Q4, under one second), the XGBoost sort (Q14), and every ResNet50 and ViT join (Q15--Q18), but is last on seven of the eight CNN queries (Q1, Q2, Q5, Q6, Q9, Q11, and Q7, on which it exceeds the 1.5-hour limit); Spark is first on the CNN joins (Q6, Q7, Q9) and second on five more; EvaDB is first on the XGBoost joins (Q8, Q10: 15.7 and 17.3 s) and never last; PostgreSQL is first on nothing and last on ten. Which system is ``fastest'' depends on the aggregate. ClickHouse has the
lowest geometric mean (98~s over the 18 queries that all four full-coverage
systems completed), owing to its pooled workers, resident models, and its
optimizer's elimination of redundant UDFs; Spark has the lowest total time
(8,920~s); and DuckDB has a geometric mean close to Spark's (212~s) but the
highest total (17,381~s), because it wins by orders of magnitude on cheap
queries and loses by the same margin on expensive ones.

\noindent\textbf{Coverage differs more than the table shows.} Spark and PostgreSQL completed all 20 queries at both scales. EvaDB cannot express CTEs or nested queries and runs 11 of the 20. DuckDB and ClickHouse completed 20 of 20 at 1k and 19 of 20 at 10k (DuckDB's Q7 exceeded 1.5 hours; ClickHouse's Q15 got an OOM). At the naive level (see Tab.~\ref{tab:speedup}), the gap widens: at 10k, ClickHouse exceeded the time limit on eight queries, PostgreSQL and DuckDB on four each (Q15--Q18), and only Spark and EvaDB completed everything (Sec.~\ref{sec:naive-vs-opt}). On the GPU (see Tab.~\ref{tab:gpu}), DuckDB and ClickHouse lose a further 8 and 9 queries to out-of-memory errors (Section~\ref{sec:gpu}).

\begin{figure}[t]\centering
\includegraphics[width=\columnwidth]{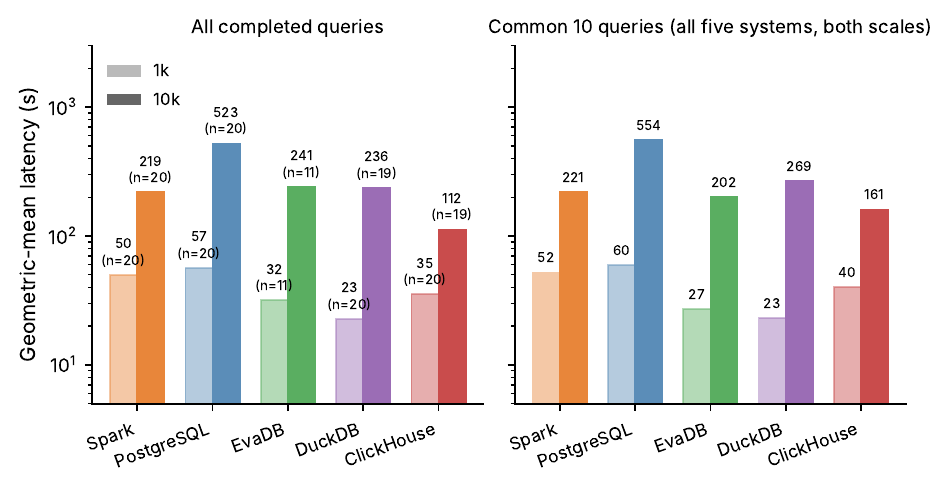}
\caption{\footnotesize Geometric-mean latency per system at 1k (light) and 10k (dark), optimized UDFs, CPU. Left: over every query the system completed at that scale ($n$ annotated); EvaDB expresses 11 of the 20, and DuckDB's and ClickHouse's 10k means omit one failed query each. Right: over the ten queries that all five systems complete (Q1, Q3, Q6, Q8--Q10, Q17--Q20). 
}\label{fig:geomean}
\end{figure}

\noindent\textbf{In aggregate, the leader changes and the field spreads.} Fig.~\ref{fig:geomean} collapses Tables~\ref{tab:reference-latency} and~\ref{tab:latency-1k} into one geometric mean per system and scale. The left panel is each system's mean over the queries it completed, which is not a fair comparison, since EvaDB's eleven are the simpler half of the workload and the two failed 10k queries are missing from DuckDB's and ClickHouse's means. The right panel restricts all five systems to the ten queries completed by all systems at both scales. At 1k the systems lie within 2.6\ensuremath{\times} of each other (DuckDB 23 s to PostgreSQL 60 s) and DuckDB is lowest. At 10k the spread opens to 3.4\ensuremath{\times} (ClickHouse 161 s to PostgreSQL 554 s), ClickHouse is lowest with Spark and EvaDB close behind (221 and 202 s), and DuckDB falls from first to fourth (269 s). The growth from 1k to 10k is itself a ranking: 4.0\ensuremath{\times} for ClickHouse and 4.3\ensuremath{\times} for Spark, whose per-query fixed costs are amortized at the larger scale; 7.5\ensuremath{\times} for EvaDB and 9.2\ensuremath{\times} for PostgreSQL, which scale with the rows; and 11.7\ensuremath{\times} for DuckDB, whose Arrow path pays a memory penalty at 10k (Sec.~\ref{sec:naive-vs-opt}). No aggregate makes any system fastest at both 1k and 10k scales.

\noindent\textbf{Finding 1.} No system dominates, and the ranking at 1k does not predict the ranking at 10k. Spark and PostgreSQL are the only systems that run all 20 queries at both 1k and 10k scales. 

\subsection{Effect of Model Sizes}\label{sec:model-weight}

We investigate this question by comparing Q1 with CNN and Q3 with XGBoost, both queries run inferences on each row of IDNet 10k table.

\noindent\textbf{Lightweight models: batch size dominates.} With XGBoost on the scan (Q3) for 10k, DuckDB finishes in under a second, ClickHouse in 1.5, Spark in 12, EvaDB in 15.7, and PostgreSQL in 55.6. DuckDB's Arrow-typed UDF hands the tree ensemble 2,048 rows per call and XGBoost's own vectorized predictor does the rest; ClickHouse's pooled workers receive whole blocks; PostgreSQL's one-row-per-call interface pays the Python and XGBoost invocation overhead 10,000 times. On the join (Q8), where the model receives features from both relations and the output is 50,000 rows, EvaDB's batched executor leads (15.7 s) and DuckDB follows (53 s). 

\noindent\textbf{Heavy models: model caching and parallelism decide.} With the CNN (Q1 on 10k), the order changes completely: ClickHouse leads the scan at 49 s, Spark follows at 100, EvaDB at 197, PostgreSQL at 256, and DuckDB at 992. Per-call overhead no longer matters because a single CNN forward pass costs tens of milliseconds; what matters is whether the model is resident (PostgreSQL's GD cache, ClickHouse's pooled processes) without repeated loading  and whether inference runs in parallel. On 48 available hardware threads, ClickHouse's one-subprocess-per-pipeline-thread model and Spark's one-worker-per-task model are the only two that fully exploit the hardware parallelism; PostgreSQL, EvaDB, and DuckDB run their UDFs in a single interpreter. DuckDB, first on XGBoost, is last on the CNN because its in-process UDF is serialized behind the interpreter lock while the engine's threads wait, and because at 10k its Arrow path is slower than its naive path (Sec.~\ref{sec:naive-vs-opt}). On the join (Q6) Spark leads at 544 s, 2.3\ensuremath{\times} ahead of ClickHouse, whose pipe serialization now carries 50,000 output rows.

\noindent\textbf{Finding 2.} For lightweight models, such as XGBoost, batch size is a dominant factor. 
For heavier neural network models, both reducing model loading times and adaptive tuning of UDF parallelism are important.

\subsection{UDF and SQL Co-Optimization}\label{sec:placement}

Moving the inference function between clauses changes latency on the same system by up to 6.9\ensuremath{\times}, and the direction of the change exposes what each optimizer knows about the UDF. Tab.~\ref{tab:udf-rows-scored} makes the mechanism visible: for each placement it counts the rows each system actually passed to the model at 1k, measured from \texttt{pg\_stat\_user\_functions} on PostgreSQL and from instrumented UDF wrappers elsewhere. The count is what the optimizer decided. Most latencies mentioned below are at 10k on CPU unless noted; the observations on 1k in Tab.~\ref{tab:latency-1k} are consistent.

\begin{table}[t]
\centering
\scriptsize
\caption{\footnotesize{Rows scored by the UDF per query at 1k for the queries reported on every system. Queries that share the same number of rows scored across systems are not shown. The 1k join produces 6,687 output rows.}}
\label{tab:udf-rows-scored}
\begin{tabular}{llrrrrr}
\toprule
Query & Model & PostgreSQL & EvaDB & DuckDB & Spark & ClickHouse  \\
\midrule
Q9  & CNN      & 1,000 & 1,000       & 1,000 & 1,000  & 6,687  \\
Q11 & CNN      & 1,000 & n/a & 6,687 & 1,000  & 1,000  \\
Q12 & XGB      & 2,027 & n/a & 6,687 & 6,687  & 2,027  \\
Q13 & CNN      & 6,687 & n/a & 6,687 & 13,374 & 6,687  \\
Q14 & XGB      & 6,687 & n/a & 6,687 & 13,374 & 6,687  \\
Q19 & ResNet50 & 1,949 & 1,949       & 1,949 & 1,949  & 1,000  \\
Q20 & ViT      & 1,949 & 1,949       & 1,949 & 1,949  & 1,000  \\
\bottomrule
\end{tabular}
\end{table}

\noindent\textbf{SELECT versus WHERE (Q7 \ensuremath{\rightarrow} Q9).} Q9 moves the CNN prediction from the projection into the join's WHERE clause, returning only rows the model does not flag. Tab.~\ref{tab:udf-rows-scored} shows two behaviors. PostgreSQL, EvaDB, DuckDB, and Spark score 1,000 rows, i.e., they evaluate the UDF once per idnet row before the join fans out to the toll records, and Q9 is 4.6--6.9\ensuremath{\times} faster than Q7: Spark 510\ensuremath{\rightarrow}110 s, PostgreSQL 1,646\ensuremath{\rightarrow}256, EvaDB 1,430\ensuremath{\rightarrow}207, DuckDB 158\ensuremath{\rightarrow}24 at 1k (its Q7 at 10k did not finish; its Q9 took 973 s). ClickHouse scores 6,687 rows, every join output, and does not speed up: 1,293\ensuremath{\rightarrow}1,187 s (1.1\ensuremath{\times}), and 127\ensuremath{\rightarrow}123 at 1k. Its optimizer treats the executable UDF as opaque and evaluates it on the full join output whether it appears in SELECT or WHERE, which is why ClickHouse, first on the CNN scan, is last on Q9. For XGBoost (Q8 \ensuremath{\rightarrow} Q10) the movement is within 0.9--1.2\ensuremath{\times} everywhere because the model is cheap enough that evaluating it on every join output costs little.

\noindent\textbf{HAVING (Q11, Q12).} Placing the UDF in a HAVING clause after a group-by gives the widest spread of any template, 60\ensuremath{\times} between first and last on the CNN. ClickHouse is first on Q11 at 71 s, followed by Spark at 107, PostgreSQL at 264, and DuckDB at 4,235 s. The row counts explain the order. The group-by on the image column reduces the join output to one group per document, and ClickHouse, Spark, and PostgreSQL all score exactly 1,000 rows, one per group, so Q11 costs ClickHouse only 5\% of its Q7, PostgreSQL 16\%, and Spark 21\%. DuckDB scores all 6,687 joined rows: its plan evaluates the HAVING predicate below the aggregate, on the ungrouped join output, so it gains nothing from the group-by and additionally pays to materialize the 400 KB grouping key through the Arrow path, which is why its Q11 costs as much as its Q6. On Q12, the XGBoost variant, the grouping key is the nine feature columns and the group-by yields 2,027 groups. ClickHouse and PostgreSQL score exactly that many rows; DuckDB and Spark again score all 6,687. ClickHouse (3.2 s) and DuckDB (7 s) are nonetheless an order of magnitude ahead of Spark (44 s) and two ahead of PostgreSQL (353 s): DuckDB's per-row evaluation is cheap enough under Arrow batching that scoring 3.3\ensuremath{\times} more rows costs little, whereas PostgreSQL's optimized Q12 is slower than its naive Q12 (262 s) because declaring the UDF IMMUTABLE lets the planner hoist the aggregate-free HAVING predicate into WHERE, moving it from 2,027 per-group evaluations to 6,687 per-row ones (Sec.~\ref{sec:naive-vs-opt}).

\noindent\textbf{ORDER BY (Q13, Q14).} Sorting join outputs by prediction forces inference on every row and then a global sort. Q13 is the slowest CNN query on every system: ClickHouse 1,337 s, Spark 1,491, DuckDB 1,797, PostgreSQL 1,822. How much the sort costs over the unsorted join (Q7) separates the systems, and Tab.~\ref{tab:udf-rows-scored} shows why: ClickHouse, PostgreSQL, and DuckDB score each of the 6,687 join outputs once, and ClickHouse pays 3\% and PostgreSQL 11\% over Q7 because both pipeline the single evaluation into the sort. Spark scores 13,374 rows, exactly twice: its plan evaluates the UDF in two separate stages, once to compute sort keys and once to produce the output, and shuffles the image column between executors for the sort, so it pays 2.9\ensuremath{\times}. The same double evaluation makes Spark's XGBoost sort (Q14: 310 s) 4.7\ensuremath{\times} its unsorted join (Q8: 66 s), while PostgreSQL's Q14 costs the same as its Q8 and ClickHouse's 1.25\ensuremath{\times}. On Q14 DuckDB's Arrow batching again dominates (116 s), with ClickHouse close behind (126 s).

\noindent\textbf{Top-$k$ (Q15, Q16 versus Q17, Q18).} Q15 and Q16 sort the ResNet50 and ViT join outputs and return only the top 100. LIMIT saves nothing: Q15 costs Spark and DuckDB the same as the full ResNet50 join Q17 (0.98 and 1.01\ensuremath{\times}), and Q16 the same as Q18 (1.01, 1.00, and 1.13\ensuremath{\times} on Spark, DuckDB, and ClickHouse). Because the sort key is the prediction, every row must be scored before any row can be discarded, and no system has a cost model that would let it do otherwise. PostgreSQL's full-output joins are 1.25--1.32\ensuremath{\times} slower than its top-$k$ versions, the cost of returning 50,000 rows with their images rather than 100 ids.

\noindent\textbf{Repeated UDF in SELECT and WHERE (Q19, Q20).} Q19 and Q20 score every document and return only those the model does not flag, naming the same UDF call in the projection and in the predicate. Tab.~\ref{tab:udf-rows-scored} shows that only ClickHouse recognizes the repetition: it scores 1,000 rows, once per document, while PostgreSQL, EvaDB, DuckDB, and Spark each score 1,949, the 1,000 rows for the filter plus the 949 passing rows again for the projection. Declaring the UDF IMMUTABLE does not change this on PostgreSQL, and EvaDB's batching does not either; both still pass 1,949 rows to the model. The latency follows the count. ClickHouse runs Q19 in 122 s and Q20 in 32 s; every other system needs 495--776 s and 341--446 s, i.e., ClickHouse is 4\ensuremath{\times} and 11\ensuremath{\times} faster than the next system, against a 2\ensuremath{\times} lead over Spark on the single-UDF scan Q1. The remaining systems are within 1.6\ensuremath{\times} of each other on both queries, with EvaDB narrowly first among them. On the GPU the pattern is the same (Table~\ref{tab:gpu}: ClickHouse 10 s on Q20 versus 250--312 s).


\noindent\textbf{Finding 3.} Moving the inference function between clauses changes latency by up to 6.9\ensuremath{\times} on the same system, and the number of rows each system passes to the model (Tab.~\ref{tab:udf-rows-scored}) accounts for the differences: ClickHouse does not push a UDF predicate below a join, but is the only system that deduplicates a UDF repeated across clauses; DuckDB evaluates a HAVING predicate on the ungrouped join output; and Spark evaluates a UDF in ORDER BY twice.

\subsection{Naive versus Optimized: What Each Knob Buys}\label{sec:naive-vs-opt}

\begin{table}[!t]\centering
\caption{\footnotesize Speedup of the optimized over the naive UDF level (naive latency $\div$ optimized latency), CPU, at 1k and 10k. Values below 1 (regressions) in italics.}\label{tab:speedup}
\scriptsize\setlength{\tabcolsep}{1.5pt}\renewcommand{\arraystretch}{1.08}
\begin{tabularx}{\columnwidth}{@{}l*{10}{>{\centering\arraybackslash}X}@{}}\toprule
 & \multicolumn{2}{c}{Spark} & \multicolumn{2}{c}{PostgreSQL} & \multicolumn{2}{c}{EvaDB} & \multicolumn{2}{c}{DuckDB} & \multicolumn{2}{c}{ClickHouse} \\
\cmidrule(lr){2-3}\cmidrule(lr){4-5}\cmidrule(lr){6-7}\cmidrule(lr){8-9}\cmidrule(lr){10-11}
Q & 1k & 10k & 1k & 10k & 1k & 10k & 1k & 10k & 1k & 10k \\\midrule
Q1 & 1.4 & 1.4 & 1.8 & 2.0 & 1.0 & 1.0 & 2.2 & \textit{0.76} & 1.1 & 30 \\
Q2 & \textit{0.95} & 1.2 & 1.8 & 2.1 & --- & --- & 2.2 & 1.2 & 1.0 & 30 \\
Q3 & \textit{0.57} & 1.8 & 2.0 & 2.4 & \textit{0.93} & \textit{0.99} & 280 & $>$280 & 11 & 205 \\
Q4 & \textit{0.60} & 1.8 & 2.0 & 2.5 & --- & --- & 140 & $>$280 & 10 & 197 \\
Q5 & \textit{0.80} & 1.5 & 3.0 & 3.6 & --- & --- & 2.1 & 1.7 & \textit{0.87} & 28 \\
Q6 & 1.5 & 1.7 & 1.9 & 1.9 & \textit{0.99} & 1.0 & 1.8 & \textit{0.61} & 6.3 & $>$4 \\
Q7 & 1.4 & 1.7 & 2.1 & 2.1 & 1.0 & 1.0 & 1.2 & FAIL & 4.9 & $>$4 \\
Q8 & 1.2 & 2.1 & 2.2 & 2.2 & 1.0 & 1.0 & 31 & 21 & 15 & 21 \\
Q9 & 1.0 & 1.5 & 1.8 & 2.1 & \textit{0.99} & \textit{0.99} & 2.3 & \textit{0.70} & 5.2 & $>$5 \\
Q10 & 1.1 & 1.8 & 2.9 & 2.2 & \textit{0.97} & \textit{0.99} & 30 & 18 & 21 & 26 \\
Q11 & \textit{0.91} & 1.5 & 2.0 & 2.2 & --- & --- & 1.1 & \textit{0.46} & 15 & 19 \\
Q12 & 1.1 & 3.5 & \textit{0.89} & \textit{0.74} & --- & --- & 857 & 155 & 6.1 & 167 \\
Q13 & 1.4 & 1.2 & 2.1 & 1.9 & --- & --- & 1.3 & 1.3 & 4.7 & $>$4 \\
Q14 & 1.2 & 1.4 & 2.1 & 2.2 & --- & --- & 20 & 10 & 12 & 14 \\
Q15 & 2.2 & 1.3 & 6.2 & $>$2 & --- & --- & 7.7 & $>$3 & $>$17 & FAIL \\
Q16 & 2.6 & 1.7 & 9.8 & $>$4 & --- & --- & 17 & $>$9 & 22 & $>$6 \\
Q17 & 2.1 & 1.5 & 5.9 & $>$2 & \textit{0.95} & \textit{0.99} & 8.4 & $>$3 & $>$17 & $>$2 \\
Q18 & 2.6 & 1.9 & 8.4 & $>$3 & \textit{0.99} & \textit{0.99} & 18 & $>$9 & 25 & $>$6 \\
Q19 & 2.2 & 1.7 & 6.1 & 6.3 & \textit{0.99} & \textit{0.99} & 6.0 & 7.1 & 1.4 & 13 \\
Q20 & 2.9 & 2.2 & 9.2 & 9.6 & 1.0 & 1.0 & 10 & 12 & 4.5 & 41 \\
\bottomrule\end{tabularx}
\par\smallskip\raggedright\scriptsize
$>$$x$: naive level exceeded the 1.5-hour limit; FAIL: optimized level did not complete or exceeded the 1.5-hour limit;  --- = not expressible.
\end{table}


Tab.~\ref{tab:speedup} reports the speedup of the optimized level over the naive level per system and query at both scales (Sec.~\ref{sec:udf-implementations}). 

\noindent
\textbf{Batching alone.} Tab.~\ref{tab:models} isolates batching with the model resident: 63$\times$ for XGBoost, 1.5--5.3$\times$ for the image models on CPU, and about 1$\times$ for the image models on the GPU. The naive-to-optimized speedups below bundle batching with caching, transfer and parallelism. For example, DuckDB’s 280$\times$ on Q3 is 63$\times$ batching and roughly 4$\times$ from Arrow-based data transfer. 

\noindent\textbf{Batching and Transfer in DuckDB.} Switching from naive to Arrow UDFs is the largest single effect in SHIBA for the lightweight model: Q3 drops from 14 s to 0.05 s at 1k and from 283 s to under a second at 10k, and Q4, Q8, Q10, Q12, and Q14 improve 10--860\ensuremath{\times}. Each Arrow call hands XGBoost 2,048 rows, and XGBoost's own predictor vectorizes over them. For ResNet50 and ViT-tiny the gain is 6--18\ensuremath{\times} at 1k and at least 3--12\ensuremath{\times} at 10k (the naive joins timed out). For the CNN the picture splits by scale: 2.1--2.3\ensuremath{\times} at 1k on the scans (Q1, Q2, Q5, Q9), 1.2--1.8\ensuremath{\times} on the joins, but at 10k the Arrow path is \emph{slower} than the naive path on Q1 (0.76\ensuremath{\times}), Q6 (0.61), Q9 (0.70), and Q11 (0.46), and on Q7 the optimized level exceeded 1.5 hours where the naive level finished in 1,937 s. The Arrow path holds a second copy of each 2,048-row batch of 400 KB images, and at 10k that copy pushes the working set past what the machine serves from memory; Q11 is the worst case because DuckDB batches 6.7\ensuremath{\times} more rows there than the other systems do (Sec.~\ref{sec:placement}). Section~\ref{sec:scaling} shows the same effect as super-linear scaling.

\noindent\textbf{Batching/Transfer and Parallelism in Spark.} Pandas UDFs with Arrow transfer enabled and models' intra-op parallelism disabled improve every query at 10k: 1.4--3.5\ensuremath{\times} for XGBoost (Q12: 153\ensuremath{\rightarrow}44 s), 1.2--1.7\ensuremath{\times} for the CNN, and 1.3--2.2\ensuremath{\times} for ResNet50 and ViT. 

\noindent\textbf{Process pooling in ClickHouse.} Replacing the per-block \texttt{executable} type with a persistent \texttt{executable\_pool} with models' intra-op parallelism disabled lead to significant payoffs at 10k: 30\ensuremath{\times} on the CNN scans (Q1: 1,458\ensuremath{\rightarrow}49 s), 14--26\ensuremath{\times} on the XGBoost joins and sort, 167--205\ensuremath{\times} on the XGBoost scans and HAVING (Q3: 308\ensuremath{\rightarrow}1.5 s), and 13--41\ensuremath{\times} on Q19 and Q20; seven of the eight naive-level queries that exceeded 1.5 hours complete in 867--3,322 s. 

\noindent\textbf{Caching the Model and Reducing Intra-op Parallelism in PostgreSQL.} Keeping the model in the GD dictionary instead of reloading it per call while reducing the UDF's intra-op parallelism buy a factor that grows with the model's load time: 2.0--2.5\ensuremath{\times} for XGBoost (Q3, Q4, Q8, Q10, Q14), 1.9--2.1\ensuremath{\times} for the CNN (Q1, Q2, Q6, Q7, Q9, Q13), 6\ensuremath{\times} for ResNet50 (Q15, Q17, Q19), and 8--10\ensuremath{\times} for ViT-tiny (Q16, Q18, Q20), with the same ratios at 1k and 10k. Caching and reducing thread contention is also a prerequisite for coverage: the naive level exceeded the time limit on all four ResNet50 and ViT joins at 10k. The optimized level changes one more thing: it declares the function IMMUTABLE, which the planner is free to act on, and the following two queries are affected by this change in different directions. Q5 gains 3.0--3.6\ensuremath{\times} because the planner now evaluates the \texttt{weight\_lbs} filter before the UDF, scoring 540 rows instead of all 1,000; Q12 regresses to 0.74--0.89\ensuremath{\times} because the planner hoists the HAVING predicate below the aggregate and scores 3.3\ensuremath{\times} more rows (Sec.~\ref{sec:placement}). 

\noindent\textbf{EvaDB.} The \texttt{batchable} and \texttt{cacheable} flags produced no measurable difference on any query at either scale (0.93--1.03\ensuremath{\times}, within run-to-run variance). EvaDB's executor batches UDF inputs regardless of the flag, and \texttt{cacheable} never fires: the one place the benchmark re-scores an input, the 949 rows that pass the filter in Q19 and Q20, EvaDB scores twice at both levels (Tab.~\ref{tab:udf-rows-scored}).

\noindent\textbf{Finding 4.} The pattern across systems is that the four useful mechanisms, batching, caching, transfer, and parallelism, are complementary. PostgreSQL caches models but cannot batch or parallelize well; DuckDB batches with Arrow-based transformation, but cannot parallelize well; Spark batches with Arrow-based serialization and parallelizes with model reloads per session; ClickHouse's pool caches and parallelizes but serializes every value as text; EvaDB batches internally and lets the user control nothing. 



\subsection{GPU Inference}\label{sec:gpu}

\begin{table}[!t]\centering
\caption{\footnotesize Latency in seconds with GPU inference, optimized UDFs, 10k scale, A10 GPU. In parentheses: speedup over the CPU result of Table~\ref{tab:reference-latency}. Best per query in bold; second best underlined.}\label{tab:gpu}
\scriptsize\setlength{\tabcolsep}{2pt}\renewcommand{\arraystretch}{1.12}
\begin{tabularx}{\columnwidth}{@{}l*{5}{>{\centering\arraybackslash}X}@{}}\toprule
Query & Spark & PostgreSQL & EvaDB & DuckDB & ClickHouse \\\midrule
Q1 & \underline{24.1 (4.2)} & 166 (1.5) & 167 (1.2) & OOM & \textbf{14 (3.5)} \\
Q2 & \underline{24.2 (4.5)} & 166 (1.5) & --- & OOM & \textbf{14 (3.5)} \\
Q3 & 4.1 (3.0) & 66.7 (0.8) & 14.6 (1.1) & \textbf{0.18} & \underline{1.5 (1.0)} \\
Q4 & 4.2 (2.9) & 67.2 (0.8) & --- & \textbf{0.21} & \underline{1.5 (1.0)} \\
Q5 & \underline{15.2 (3.7)} & 90.6 (1.6) & --- & 101 (2.7) & \textbf{7.2 (3.5)} \\
Q6 & \textbf{154 (3.5)} & 1,457 (1.4) & \underline{1,040 (1.4)} & OOM & OOM \\
Q7 & \textbf{142 (3.6)} & 1,055 (1.6) & \underline{1,032 (1.4)} & OOM & OOM \\
Q8 & \underline{33 (2.0)} & 501 (0.8) & \textbf{16.2 (1.0)} & 33.2 (1.6) & 106 (1.0) \\
Q9 & \textbf{34.1 (3.2)} & \underline{169 (1.5)} & 172 (1.2) & OOM & OOM \\
Q10 & 32.5 (2.3) & 513 (0.8) & \textbf{15.1 (1.1)} & \underline{28.1 (2.2)} & 75 (1.1) \\
Q11 & \textbf{33.3 (3.2)} & \underline{178 (1.5)} & --- & OOM & OOM \\
Q12 & 25.6 (1.7) & 428 (0.8) & --- & \textbf{2.6 (2.7)} & \underline{3.3 (1.0)} \\
Q13 & \textbf{388 (3.8)} & \underline{1,051 (1.7)} & --- & OOM & OOM \\
Q14 & 174 (1.8) & 500 (0.8) & --- & \textbf{57.3 (2.0)} & \underline{129 (1.0)} \\
Q15 & 1,065 (2.4) & \underline{1,015 (2.4)} & --- & \textbf{485 (3.5)} & OOM \\
Q16 & \underline{829 (1.4)} & 1,003 (1.4) & --- & \textbf{464 (1.3)} & OOM \\
Q17 & 1,087 (2.3) & 1,481 (2.1) & \underline{902 (2.6)} & \textbf{495 (3.5)} & OOM \\
Q18 & 845 (1.4) & 1,456 (1.3) & 869 (1.3) & \underline{482 (1.3)} & \textbf{376 (2.6)} \\
Q19 & 324 (2.4) & \underline{320 (2.4)} & \textbf{299 (1.7)} & OOM & OOM \\
Q20 & \underline{250 (1.4)} & 312 (1.4) & 290 (1.2) & 299 (1.3) & \textbf{10 (3.2)} \\
\bottomrule\end{tabularx}
\par\smallskip\raggedright\scriptsize
--- = not expressible; OOM = out of memory (device or host). Speedups below 1 mean the GPU run was slower. 
\end{table}

Tab.~\ref{tab:gpu} repeats the 10k measurement with inference on one A10, for all 20 queries, with the speedup over the CPU result in parentheses. Our observations are summarized as follows.

\textbf{Speedups are bounded by CPU-side decode, not by the device.}
Outside any database, inference on the A10 costs 15--17~ms per row for
all three image models, batched or one row per call, and the per-row
cost is the same at 1k, 10k, and 100k (Tab.~IV), since CPU-side base64 decoding becomes the bottleneck. 
The single-interpreter systems sit at this ceiling or below it. On the
CNN scan Q1 at 10k, PostgreSQL (166~s) and EvaDB (167~s) match the
standalone single process (165.9~s) within 1\%, and PostgreSQL does so
again at 100k (1,741 vs. 1,745~s). Their speedups over CPU are accordingly 1.2--1.7$\times$ on
the CNN and ViT and 2.1--2.6$\times$ on ResNet50
(Tab. \ref{tab:gpu}). The out-of-process systems go under the floor by
decoding on many workers: Spark's Q1 (24.1~s) is 6.9$\times$ below it
and ClickHouse's (14~s) 11.8$\times$, short of the 48 workers they run; Spark gains 3.2--4.6$\times$ on the CNN queries,
2.3--2.4$\times$ on ResNet50 and 1.4$\times$ on ViT-tiny, ClickHouse
3.5$\times$ on the CNN scans and 2.6--3.2$\times$ on the ViT queries it
completes. 

\noindent\textbf{The GPU costs coverage.} At the optimized level, DuckDB fails eight queries at 10k with out-of-memory errors (seven of the eight CNN queries, all but Q5, plus Q19) and ClickHouse nine (every CNN join or sort, Q6, Q7, Q9, Q11, Q13; all three ResNet50 queries; and Q16). At the naive level both complete all CNN queries. The mechanisms that help on the CPU are what fail on the device: DuckDB's Arrow path moves a 2,048-row batch of decoded images to the GPU at once, and ClickHouse's pooled workers each hold a CUDA context and a copy of the model on a 24 GB device. Spark and PostgreSQL complete all 20 queries on the GPU at 10k, EvaDB all 11; Spark is first on every CNN join and sort (Q6, Q7, Q9, Q11, Q13), DuckDB on the XGBoost and heavy-model queries it completes, and ClickHouse on the scans.

\noindent\textbf{Finding 5.} A GPU speeds inference by 1.2--4.6\ensuremath{\times}, most for the system whose UDFs run in parallel processes (Spark) and least for single-interpreter systems. The gain is bounded by per-image decode and preprocessing on the host. At the optimized level the GPU removes 8 of 20 queries from DuckDB and 9 from ClickHouse because of device memory exhaustion.

\subsection{Where the Time Goes}\label{sec:decomposition}

We decompose one query per relational shape, scan (Q1), join (Q7), group-by with the UDF in HAVING (Q11), and global sort (Q13), all with the CNN, plus the XGBoost scan (Q3) to show the same shape with a cheap model; the remaining queries are variants of these shapes.

\begin{figure}[t]\centering
\includegraphics[width=\columnwidth]{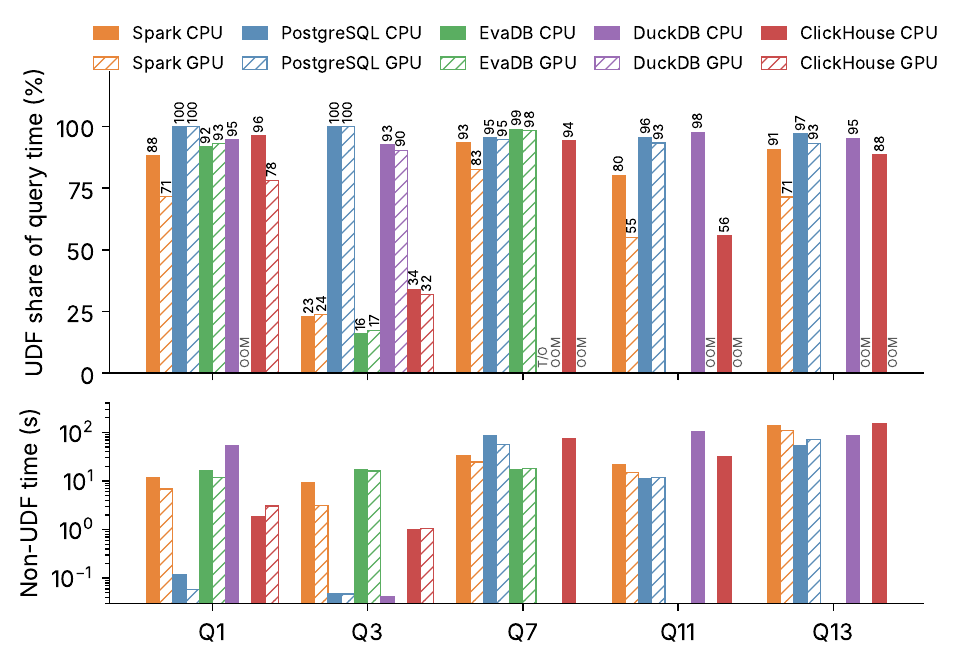}
\caption{\footnotesize Where the time goes for the optimized UDFs at 10k on Q1, Q3, Q7, Q11, and Q13, CPU (solid) and GPU (hatched), one instrumented run per bar. Top: share of query time spent in the UDF. Bottom: the remainder in seconds (relational operators, result transfer, and session or pool start-up), log scale. T/O and OOM mark runs that did not complete; EvaDB cannot express Q11 and Q13.}\label{fig:results-2}
\end{figure}

Fig.~\ref{fig:results-2} attributes the time of Q1, Q3, Q7, Q11, and Q13 to the UDF and to everything else, on all five systems, on CPU and on the GPU. UDF time is what each system's instrumentation charges to the Python function (Section~\ref{sec:measurement}); the remainder is relational operators, result transfer, and, for the out-of-process systems, session or pool start-up. Three observations follow.

\noindent\textbf{Wherever the model is expensive, the UDF is the query.} On the image-model queries (Q1, Q7, Q11, Q13) the UDF accounts for 80--100\% of CPU time on every system, with one exception: ClickHouse on Q11 (56\%), where the group-by over the 400 KB image column runs in the engine before the pooled workers see one row per group. The global sort in Q13, the operator we expected to surface, costs PostgreSQL 54 of 1,789 seconds (35 in the sort, 19 returning 64,493 rows with their images to the client), DuckDB 87 of 1,797, Spark 138 of 1,491, and ClickHouse 154 of 1,337: 3--12\%, and under 5\% on the in-process systems. PostgreSQL's non-UDF time is largely outside the executor; on Q7, 33 of its 85 non-UDF seconds are the client reading the result.

\noindent\textbf{Where the model is cheap, fixed costs are the query.} On the XGBoost scan Q3, the UDF is 16--34\% of the time on Spark, EvaDB, and ClickHouse, and the bottom panel shows the remainder is a constant, not relational work: 9 s of session start-up for Spark, 16--17 s of executor overhead for EvaDB (the same on Q1 and Q7), and 1 s of pool start-up for ClickHouse. PostgreSQL, which has no such constant, is at 100\% even here, because its per-row invocation makes the UDF expensive on any model; DuckDB finishes the whole query in 0.6 s. Nothing in Q3 is engine time; it is the cost of reaching Python at all.

\noindent\textbf{The GPU lowers the UDF share only for the systems that use it.} Moving inference to the A10 cuts Spark's UDF share on the image queries from 80--93\% to 55--83\%, because its parallel workers shrink the UDF time about 4\ensuremath{\times} while session and shuffle costs stay put; ClickHouse's share on Q1 falls from 96\% to 78\% for the same reason. The single-interpreter systems keep their shares (PostgreSQL 93--100\%, EvaDB 93--98\%), because per-image decode in one interpreter is still the dominant cost. DuckDB and ClickHouse lose most GPU cells to memory exhaustion (Sec.~\ref{sec:gpu}).


\noindent\textbf{Finding 6.} Inference within the UDF is the bottleneck. On every query with an image model the UDF is 80--100\% of query time and the relational operators, including a global sort over the joined tuples, stay under 12\%; on the lightweight model the remainder is the fixed cost of reaching Python, not engine work. The relational execution model is a second-order factor; the UDF path is first-order.

\subsection{Scaling}\label{sec:scaling}

With 10\ensuremath{\times} the documents from 1k to 10k, the ratio of the two latencies (Table~\ref{tab:reference-latency} over Table~\ref{tab:latency-1k}), the in-process, single-interpreter systems scale linearly: PostgreSQL 8.2--10.7\ensuremath{\times} on all 20 queries and EvaDB 7.6--12.3\ensuremath{\times} on all but the XGBoost joins (Q8, Q10: 2.3--2.5\ensuremath{\times}, where fixed cost dominates).

The two out-of-process systems, Spark and ClickHouse, scale sub-linearly on scans and linearly on joins. Spark's fixed session and JVM start-up costs, about 10--15 s, make Q3 and Q4 \emph{similar} at 10k and 1k (0.8--0.9\ensuremath{\times}), hold the CNN scans to 4.8--5.0\ensuremath{\times} and the XGBoost and CNN-filter joins (Q8--Q11) to 2.3--3.2\ensuremath{\times}, while the heavy-model joins and the sorts scale 7.2--9.1\ensuremath{\times} and Q13, whose shuffle grows with the output, 13.6\ensuremath{\times}. ClickHouse shows the widest spread of any system: 0.6\ensuremath{\times} on Q3, Q4, and Q12, 1.1--1.5\ensuremath{\times} on the CNN scans, and 6.5--10.6\ensuremath{\times} on every join, where moving $50,000$ joined rows across pipe as text dominates the latency.

DuckDB scales super-linearly on the CNN queries over the image column: 40\ensuremath{\times} on Q1, 30\ensuremath{\times} on Q2, 41\ensuremath{\times} on Q9, 26--27\ensuremath{\times} on Q6 and Q11, 19\ensuremath{\times} on Q5, 12\ensuremath{\times} on Q13, and beyond the limit on Q7, against 7--9\ensuremath{\times} on the ResNet50 and ViT joins and 13--19\ensuremath{\times} on the XGBoost joins. The naive level scales 9--16\ensuremath{\times} on the same queries, so the super-linearity belongs to the Arrow path, not the engine: DuckDB materializes the join output, 20 GB of base64 text at 10k, before the UDF consumes it, and the optimized path holds an additional copy per batch. With 125 GB available memory, the result is paging rather than the out-of-memory failures seen on smaller machines, but the time penalty is the same order of magnitude.

\begin{table}[!t]\centering
\caption{\footnotesize Latency in seconds at the 100k scale, optimized UDFs. Best per device and query in bold; second best underlined.}\label{tab:latency-100k}
\scriptsize\setlength{\tabcolsep}{1pt}\renewcommand{\arraystretch}{1.1}
\begin{tabularx}{\columnwidth}{@{}l*{10}{>{\centering\arraybackslash}X}@{}}\toprule
 & \multicolumn{5}{c}{CPU} & \multicolumn{5}{c}{GPU} \\\cmidrule(lr){2-6}\cmidrule(lr){7-11}
Q & SP & PG & EV & DD & CH & SP & PG & EV & DD & CH \\\midrule
Q1 & \underline{1,334} & 3,199 & 2,247 & OOM & \textbf{472} & \underline{459} & 1,741 & 1,930 & OOM & \textbf{159} \\
Q2 & \underline{1,333} & 2,952 & --- & OOM & \textbf{461} & \underline{466} & 1,819 & --- & OOM & \textbf{131} \\
Q3 & 62 & 578 & 266 & \textbf{2.0} & \underline{14} & 63 & 699 & 273 & \textbf{2.4} & \underline{14} \\
Q4 & 63 & 582 & --- & \textbf{1.7} & \underline{14} & 63 & 694 & --- & \textbf{1.9} & \underline{14} \\
Q5 & \underline{715} & 1,531 & --- & 1,499 & \textbf{253} & \textbf{271} & \underline{1,051} & --- & 1,123 & OOM \\
Q6 & T/O & T/O & OOM & T/O & T/O & \textbf{2,996} & T/O & OOM & OOM & OOM \\
Q7 & T/O & T/O & OOM & T/O & T/O & \textbf{2,904} & T/O & OOM & OOM & OOM \\
Q8 & \underline{376} & OOM & \textbf{267} & OOM & OOM & \underline{561} & OOM & \textbf{281} & OOM & OOM \\
Q9 & \textbf{1,338} & 3,148 & \underline{2,380} & OOM & T/O & \textbf{493} & \underline{1,888} & 1,927 & OOM & OOM \\
Q10 & \underline{386} & OOM & \textbf{265} & OOM & OOM & \underline{514} & OOM & \textbf{280} & OOM & OOM \\
Q11 & \textbf{1,359} & \underline{3,234} & --- & T/O & OOM & \textbf{492} & \underline{2,004} & --- & OOM & OOM \\
Q12 & 205 & 3,781 & --- & \textbf{10} & \underline{18} & 206 & 4,663 & --- & \textbf{13} & \underline{17} \\
Q13 & T/O & T/O & --- & T/O & T/O & T/O & T/O & --- & OOM & OOM \\
Q14 & \textbf{4,319} & T/O & --- & OOM & OOM & \textbf{4,413} & T/O & --- & OOM & OOM \\
Q15 & T/O & T/O & --- & T/O & FAIL & T/O & T/O & --- & OOM & FAIL \\
Q16 & T/O & T/O & --- & T/O & T/O & T/O & T/O & --- & OOM & FAIL \\
Q17 & T/O & T/O & OOM & T/O & T/O & T/O & T/O & OOM & OOM & FAIL \\
Q18 & T/O & OOM & OOM & T/O & T/O & T/O & T/O & OOM & OOM & OOM \\
Q19 & T/O & T/O & \underline{5,183} & T/O & \textbf{1,175} & \underline{3,451} & 3,516 & \textbf{3,232} & FAIL & FAIL \\
Q20 & 3,572 & 4,889 & \underline{3,432} & 4,066 & \textbf{314} & \underline{2,646} & 3,452 & FAIL & 3,374 & \textbf{106} \\
\bottomrule\end{tabularx}
\par\smallskip\raggedright\scriptsize
SP = Spark, PG = PostgreSQL, EV = EvaDB, DD = DuckDB, CH = ClickHouse. --- = not expressible; T/O = exceeded the 1.5-hour limit; OOM = out of device/host memory; FAIL = terminated with an error.
\end{table}

\noindent\textbf{100k: the limit is memory and the time budget, not throughput.} Tab.~\ref{tab:latency-100k} gives the 100k results on CPU and GPU. At 100k the idnet relation alone is about 41 GB of base64 text and every join output about 200 GB, more than 125 GB of available memory, and the table is dominated by what did not finish. On CPU, no system completed any CNN, ResNet50, or ViT join or sort (Q6, Q7, Q13, Q15--Q18) within 1.5 hours: 7 of the 20 queries have no result on any system. Spark completed 12 of 20, PostgreSQL 9, ClickHouse 8, DuckDB 5, and EvaDB 7 of the 11 it can express. The failures sort by mechanism. DuckDB exhausts host memory on every query that materializes the image column at this scale, scans included (Q1, Q2, Q8--Q10, Q14: RAM), and keeps only the queries whose inputs are the nine feature columns (Q3, Q4, Q12) or whose filter or model halves the work (Q5, Q20). ClickHouse exhausts memory on the XGBoost joins (Q8, Q10, Q14) and on Q11, and exceeds the 1.5 hour limit on Q9. PostgreSQL exhausts memory on Q8, Q10, and Q18, the joins that return every output row with its image, while its CNN joins that return fewer rows (Q9, Q11) complete. EvaDB, whose batched executor completes the scans and the CNN and XGBoost joins (Q1, Q3, Q8--Q10, Q19, Q20), runs out of memory on queries that loads an image model over the join (Q6, Q7, Q17, Q18). Spark, which spills to disk, is the only system that completes every XGBoost and CNN filter join on CPU (Q8--Q11, Q14), and on the GPU it is the only system to complete the CNN joins Q6 and Q7.


On the GPU, Spark completes 15 of 20 queries, PostgreSQL 10, ClickHouse 6, DuckDB 5, and EvaDB 6 of 11; no system completes Q13 or Q15--Q18 on either device. The 10k\ensuremath{\rightarrow}100k ratios on the GPU are the same as on the CPU for PostgreSQL (10.3--11.6\ensuremath{\times}), EvaDB (11.2--11.6\ensuremath{\times} on the CNN, 17--19\ensuremath{\times} on XGBoost), and ClickHouse (9.1--11.4\ensuremath{\times}), but Spark scales 14.5--20.5\ensuremath{\times} on every CNN and XGBoost query (Q1--Q11) and 25\ensuremath{\times} on Q14, against 10.6--10.7\ensuremath{\times} on the ResNet50 and ViT queries (Q19, Q20); where a forward pass is cheap, Spark's parallel workers contend for the one device, and where it is expensive the device is the bottleneck for one worker at a time. The GPU speedups themselves hold at 100k: Spark 2.6--2.9\ensuremath{\times} on the CNN queries, ClickHouse 3.0--3.5\ensuremath{\times}, PostgreSQL 1.4--1.8\ensuremath{\times}, EvaDB 1.2\ensuremath{\times}, and no speedups on the XGBoost queries, which do not fully utilize the GPU.

\noindent\textbf{Finding 7.} In-process systems scale linearly with data until they exhaust memory; DuckDB reaches that point at 10k and is 41\ensuremath{\times} slower for 10\ensuremath{\times} the data, and fails on most of image-bearing queries at 100k, while EvaDB and PostgreSQL fail on the queries that process the most image rows. Out-of-process systems scale from a higher constant and sub-linearly on scans until their fixed costs are amortized, after which ClickHouse's scans and Spark's joins scale linearly; at 100k Spark's disk spilling makes it the system that completes the most CNN and XGBoost joins within 1.5 hours.


\subsection{Developer Effort}\label{sec:effort}

Tab.~\ref{tab:results-11} illustrates the required development efforts for the first author of this work, who is competent with SQL but has no prior experience with these five systems. 

\begin{table}[tp]\centering
\caption{\footnotesize Developer effort per system}\label{tab:results-11}
\scriptsize\setlength{\tabcolsep}{1pt}\renewcommand{\arraystretch}{1.06}
\begin{tabularx}{\columnwidth}{@{}c>{\raggedright\arraybackslash}p{0.3\columnwidth}>{\raggedright\arraybackslash}X@{}}\toprule
 & Measure & Value \\\midrule

\multirow{3}{*}{\rotatebox{90}{DuckDB}}
 & LOC naive / $+\Delta$ opt. & 103 / +15 (change type= and signature) \\
 & Docs pages / hours & 1 / $<$0.5 \\
 & Schema changes & none \\\midrule

\multirow{3}{*}{\rotatebox{90}{Spark}}
 & LOC naive / $+\Delta$ opt. & 135 / +30 (@pandas\_\allowbreak udf, Pandas input) \\
 & Docs pages / hours & 2 / $<$1 \\
 & Schema changes & none \\\midrule

\multirow{3}{*}{\rotatebox{90}{PostgreSQL}}
 & LOC naive / $+\Delta$ opt. & 120 / +40 (GD cache, IMMUTABLE) \\
 & Docs pages / hours & 2 / $<$1 \\
 & Schema changes & pg\_\allowbreak hba.conf, postgresql.conf; system-level Python packages \\\midrule

\multirow{3}{*}{\rotatebox{90}{EvaDB}}
 & LOC naive / $+\Delta$ opt. & 196 / +20 (setup flags) \\
 & Docs pages / hours & $>$50 (read source code) / 40 \\
 & Schema changes & backend switched to PostgreSQL; schema declared manually; USE statements \\\midrule

\multirow{3}{*}{\rotatebox{90}{ClickHouse}}
 & LOC naive / $+\Delta$ opt. & 144 / +60 (executable\_\allowbreak pool, XML, chunk header) \\
 & Docs pages / hours & $>$20 (3rd party references) / 50 \\
 & Schema changes & NULL and BINARY types changed; XML registration per column; timeouts \\
\bottomrule\end{tabularx}\end{table}

DuckDB required minutes: the naive function works as written, and the optimized level is a one-argument change documented on the same page. Spark required a session-level UDF re-registration per run and an iterative Pandas UDF signature change. PostgreSQL required configuration outside the UDF (authentication and system-level package installation) and the GD idiom. EvaDB's documentation was inconsistent with its behavior, and its default SQLite backend had to be replaced by PostgreSQL before any table could be loaded. ClickHouse, even its naive variant, was the most expensive by a margin: the executable-UDF interface requires an XML registration listing every argument, the standard-input path cannot carry the image column, timeouts must be raised for a model of the CNN's size, and none of these constraints is stated in the documentation's examples.


\noindent\textbf{Finding 8.} Development takes under an hour in DuckDB, Spark, and PostgreSQL, and days in EvaDB and ClickHouse, almost entirely in reading documentation and data-loading work rather than UDF development. 



%% file: conclusions.tex
\section{Conclusion and Future Work}
\label{sec:conclusion}

\SHIBA benchmarks SQL queries that combine ML
inference with image and relational data: three scales, four models, 20
queries, five systems, naive and optimized Python UDFs on CPU and GPU. No
system is best everywhere, but the results sort into clear choices. For
lightweight tabular models, pick a system that batches: DuckDB's Arrow UDFs
score 10k rows in under a second, while
PostgreSQL's one-call-per-row interface costs 40--60$\times$ DuckDB on the
same scans. For image models on scans that fit in memory, pick ClickHouse:
lowest CNN scan times on CPU, 3.5$\times$ on the GPU, and the only system
that deduplicates a UDF repeated across clauses. For image models over joins, sorts, or at 100k, pick Spark: on CPU it
is the only system that completes every XGBoost join at 100k, on the
GPU the only one that completes the CNN joins, and it gains most from a
GPU (3.2--4.6$\times$). In addition, choose PostgreSQL when an existing deployment matters more than latency. Two
cross-cutting lessons: a GPU helps only as far as a system can parallelize
per-image decode, which bounds single-interpreter systems at
1.2--1.7$\times$; and the UDF knobs (batching, caching, pooling, threads)
explain more of the spread than the engine, so a system should never be
judged by its naive implementation.

Future work will extend SHIBA to additional database
systems, embedding and vision--language models,
distributed and GPU-resident inference, and more real-world image/video analytics workloads.

%% file: appendix.tex
\newpage
\section{Appendix}

\subsection{Queries Developed in this Benchmark}
\label{sec:queries}

\begin{lstlisting}[language=SQL, caption={Q1}, label={lst:q1}]
SELECT gender, predict_cnn(imageData) AS my_predictions 
FROM idnet
\end{lstlisting}

\begin{lstlisting}[language=SQL, caption={Q2}, label={lst:q2}]
WITH cte AS
      (SELECT gender, predict_cnn(imageData) AS my_predictions from idnet) 
SELECT gender, my_predictions, count(my_predictions) AS count_predictions 
FROM cte 
GROUP BY gender, my_predictions
 \end{lstlisting}

 \begin{lstlisting}[language=SQL, caption={Q3}, label={lst:q3}]
SELECT gender, predict_xgboost(gender, ethnicity, class, eye_color, hair_color, is_donor, is_veteran, height_inches, weight_lbs) AS my_predictions 
FROM idnet
 \end{lstlisting}

  \begin{lstlisting}[language=SQL, caption={Q4}, label={lst:q4}]
WITH cte AS (
    SELECT gender, predict_xgboost(gender, ethnicity, class, eye_color, hair_color, is_donor, is_veteran, height_inches, weight_lbs) AS my_predictions 
    FROM idnet
 ) 
SELECT gender, my_predictions, count(my_predictions) AS count_predictions 
FROM cte 
GROUP BY gender, my_predictions

 \end{lstlisting}

  \begin{lstlisting}[language=SQL, caption={Q5}, label={lst:q5}]
WITH cte AS (
   SELECT gender, weight_lbs, predict_cnn(imageData) AS my_predictions 
   FROM idnet) 
SELECT gender, my_predictions, count(my_predictions) AS count_predictions 
FROM cte where weight_lbs > 150 
GROUP BY gender, my_predictions

 \end{lstlisting}

  \begin{lstlisting}[language=SQL, caption={Q6}, label={lst:q6}]
SELECT lst.*, jd.*, greatest(predict_cnn(lst.imageData),
    predict_xgboost(
    lst.gender,
    lst.ethnicity, lst.class, jd.driver_eye_color, jd.driver_hair_color, lst.is_donor, lst.is_veteran, lst.height_inches, jd.driver_weight)) 
FROM idnet AS lst INNER JOIN tolltable AS jd ON lst.license_number = jd.license_number
 \end{lstlisting}

  \begin{lstlisting}[language=SQL, caption={Q7}, label={lst:q7}]
SELECT lst.*, jd.*, predict_cnn(lst.imageData) AS my_predictions 
FROM idnet AS lst INNER JOIN tolltable AS jd ON lst.license_number = jd.license_number
 \end{lstlisting}

  \begin{lstlisting}[language=SQL, caption={Q8}, label={lst:q8}]

SELECT lst.*, jd.*, predict_xgboost(lst.gender, lst.ethnicity, lst.class, jd.driver_eye_color, jd.driver_hair_color, lst.is_donor, lst.is_veteran, lst.height_inches, jd.driver_weight) AS my_predictions 
FROM idnet AS lst INNER JOIN tolltable AS jd ON lst.license_number = jd.license_number
 \end{lstlisting}

  \begin{lstlisting}[language=SQL, caption={Q9}, label={lst:q9}]
SELECT lst.*, jd.* 
FROM idnet AS lst INNER JOIN tolltable AS jd ON lst.license_number = jd.license_number 
WHERE round(predict_cnn(lst.imageData))=0

 \end{lstlisting}

  \begin{lstlisting}[language=SQL, caption={Q10}, label={lst:q10}]
SELECT lst.*, jd.*
FROM idnet AS lst INNER JOIN tolltable AS jd ON lst.license_number = jd.license_number 
WHERE round(predict_xgboost(lst.gender, lst.ethnicity, lst.class, jd.driver_eye_color, jd.driver_hair_color, lst.is_donor, lst.is_veteran, lst.height_inches, jd.driver_weight))=0
 \end{lstlisting}

  \begin{lstlisting}[language=SQL, caption={Q11}, label={lst:q11}]
WITH cte AS (
   SELECT lst.imageData, lst.gender, lst.eye_color, jd.driver_hair_color 
   FROM idnet AS lst INNER JOIN tolltable AS jd ON lst.license_number = jd.license_number) 
SELECT imageData, gender, eye_color, count(driver_hair_color) AS count_hair 
FROM cte
GROUP BY imageData, gender, eye_color 
HAVING round(predict_cnn(imageData))=0

 \end{lstlisting}

\begin{lstlisting}[language=SQL, caption={Q12}, label={lst:q12}]
WITH cte AS (SELECT lst.gender, lst.ethnicity, lst.class, jd.driver_eye_color, jd.driver_hair_color, lst.is_donor, lst.is_veteran, lst.height_inches, jd.driver_weight FROM idnet AS lst INNER JOIN tolltable AS jd on lst.license_number = jd.license_number) SELECT *, count(class) AS count_class 
FROM cte 
GROUP BY gender, ethnicity, class, driver_eye_color, driver_hair_color, is_donor, is_veteran, height_inches, driver_weight 
HAVING round(predict_xgboost(gender, ethnicity, class, driver_eye_color, driver_hair_color, is_donor, is_veteran, height_inches, driver_weight))=0
\end{lstlisting}

  \begin{lstlisting}[language=SQL, caption={Q13}, label={lst:q13}]
SELECT lst.*, jd.* 
FROM idnet AS lst INNER JOIN tolltable AS jd ON lst.license_number = jd.license_number
ORDER BY predict_cnn(lst.imageData) DESC
 \end{lstlisting}

  \begin{lstlisting}[language=SQL, caption={Q14}, label={lst:q14}]
SELECT lst.*, jd.* 
FROM idnet AS lst INNER JOIN tolltable AS jd on lst.license_number = jd.license_number 
ORDER BY predict_xgboost(lst.gender, lst.ethnicity, lst.class, jd.driver_eye_color, jd.driver_hair_color, lst.is_donor, lst.is_veteran, lst.height_inches, jd.driver_weight) DESC
  \end{lstlisting}

  \begin{lstlisting}[language=SQL, caption={Q15}, label={lst:q15}]
SELECT lst.id, jd.toll_id, predict_resnet50(lst.imageData) AS score
FROM idnet AS lst JOIN tolltable AS jd ON lst.license_number = jd.license_number
ORDER BY score DESC
LIMIT 100;

  \end{lstlisting}

  \begin{lstlisting}[language=SQL, caption={Q16}, label={lst:q16}]
SELECT lst.id, jd.toll_id, predict_vit(lst.imageData) AS score
FROM idnet AS lst JOIN tolltable AS jd ON lst.license_number = jd.license_number
ORDER BY score DESC
LIMIT 100;
  \end{lstlisting}

  \begin{lstlisting}[language=SQL, caption={Q17}, label={lst:q17}]
select lst.*, jd.*, greatest(
                predict_xgboost(lst.gender, lst.ethnicity, lst.class, jd.driver_eye_color, jd.driver_hair_color, lst.is_donor, lst.is_veteran, lst.height_inches, jd.driver_weight),
            predict_resnet50(lst.imageData)
                            ) from idnet as lst 
        inner join tolltable as jd on lst.license_number = jd.license_number 
  \end{lstlisting}
  
\begin{lstlisting}[language=SQL, caption={Q18}, label={lst:q18}]
select lst.*, jd.*, greatest(
                predict_xgboost(lst.gender, lst.ethnicity, lst.class, jd.driver_eye_color, jd.driver_hair_color, lst.is_donor, lst.is_veteran, lst.height_inches, jd.driver_weight),
            predict_vit(lst.imageData)
                            ) from idnet as lst 
        inner join tolltable as jd on lst.license_number = jd.license_number 
  \end{lstlisting}

\begin{lstlisting}[language=SQL, caption={Q19}, label={lst:q19}]
select gender, predict_resnet50(imageData) as my_predictions from idnet where round(predict_resnet50(imageData))=0
  \end{lstlisting}

\begin{lstlisting}[language=SQL, caption={Q20}, label={lst:q20}]
select gender, predict_vit(imageData) as my_predictions from idnet where round(predict_vit(imageData))=0
  \end{lstlisting}